\documentclass[twocolumn]{aastex631}
\usepackage{amsmath}
\usepackage{makecell}

\begin{document}

\title{The near infrared SED of young star clusters in the FEAST galaxies: an overview from SLUG}

\correspondingauthor{Alex Pedrini}
\email{alex.pedrini@astro.su.se}

\author[0000-0002-8222-8986]{Alex Pedrini}
\affiliation{Department of Astronomy, Oskar Klein center, Stockholm University, AlbaNova University center, SE-106 91 Stockholm, Sweden}

\author[0000-0002-8192-8091]{Angela Adamo}
\affiliation{Department of Astronomy, Oskar Klein center, Stockholm University, AlbaNova University center, SE-106 91 Stockholm, Sweden}

\author[0000-0003-3893-854X]{Mark R. Krumholz}
\affiliation{Research School of Astronomy \& Astrophysics, Australian National University, 233 Mt Stromlo Rd, Stromlo, ACT 2611, Australia}

\author[0000-0001-8068-0891]{Arjan Bik}
\affiliation{Department of Astronomy, Oskar Klein center, Stockholm University, AlbaNova University center, SE-106 91 Stockholm, Sweden}

\author[0000-0002-5189-8004]{Daniela Calzetti}
\affiliation{Department of Astronomy, University of Massachusetts, 710 North Pleasant Street, Amherst, MA 01003, USA}

\author[0000-0002-1000-6081]{Sean T. Linden}
\affiliation{School of Physics and Astronomy, Rochester Institute of Technology, 84 Lomb Memorial Drive, Rochester, NY 14623, USA}
\affiliation{Steward Observatory, University of Arizona, 933 N Cherry Avenue, Tucson, AZ 85721, USA}

\author[0009-0003-6182-8928]{Giacomo Bortolini}
\affiliation{Department of Astronomy, Oskar Klein center, Stockholm University, AlbaNova University center, SE-106 91 Stockholm, Sweden}

\author[0000-0003-4910-8939]{Benjamin Gregg}
\affiliation{Department of Astronomy, University of Massachusetts, 710 North Pleasant Street, Amherst, MA 01003, USA}

\author[0009-0008-4009-3391]{Varun Bajaj}
\affiliation{Space Telescope Science Institute, 3700 San Martin Drive, Baltimore, MD 21218, USA}

\author[0000-0002-2918-7417]{Jenna E. Ryon}
\affiliation{Space Telescope Science Institute, 3700 San Martin Drive, Baltimore, MD 21218, USA}

\author[0000-0003-3479-4606]{Eric P. Andersson}
\affiliation{Department of Astrophysics, American Museum of Natural History, 200 Central Park West, New York, NY 10024, USA}

\author[0000-0001-6464-3257]{Matteo Correnti}
\affiliation{INAF Osservatorio Astronomico di Roma, Via Frascati 33, 00078, Monteporzio Catone, Rome, Italy}
\affiliation{ASI-Space Science Data Center, Via del Politecnico, I-00133, Rome, Italy}

\author[0000-0002-5259-4774]{Ana Duarte-Cabral}
\affiliation{Cardiff Hub for Astrophysics Research and Technology (CHART), School of Physics \& Astronomy, Cardiff University, The Parade, CF24 3AA Cardiff, UK}

\author[0000-0002-1723-6330]{Bruce~G.~Elmegreen}\affiliation{Katonah, NY 10536, USA}

\author[0000-0002-2199-0977]{Helena Faustino Vieira}
\affiliation{Department of Astronomy, Oskar Klein center, Stockholm University, AlbaNova University center, SE-106 91 Stockholm, Sweden}

\author[0000-0002-3247-5321]{Kathryn~Grasha}
\altaffiliation{ARC DECRA Fellow}
\affiliation{Research School of Astronomy and Astrophysics, Australian National University, Canberra, ACT 2611, Australia}   
\affiliation{ARC Centre of Excellence for All Sky Astrophysics in 3 Dimensions (ASTRO 3D), Australia}

\author[0000-0001-8348-2671]{Kelsey E. Johnson}
\affiliation{Department of Astronomy, University of Virginia, Charlottesville, VA 22904, USA}

\author[0000-0001-8490-6632]{Thomas S.-Y. Lai}
\affil{IPAC, California Institute of Technology, 1200 E. California Blvd., Pasadena, CA 91125}

\author[0009-0009-5509-4706]{Margot Lapeer}
\affiliation{Department of Astronomy, University of Massachusetts, 710 North Pleasant Street, Amherst, MA 01003, USA}

\author[0000-0003-1427-2456]{Matteo Messa}
\affiliation{INAF – OAS, Osservatorio di Astrofisica e Scienza dello Spazio di Bologna, via Gobetti 93/3, I-40129 Bologna, Italy}

\author[0000-0002-3005-1349]{Göran Östlin}
\affiliation{Department of Astronomy, Oskar Klein center, Stockholm University, AlbaNova University center, SE-106 91 Stockholm, Sweden}

\author[0000-0001-6326-7069]{Julia Roman-Duval}
\affiliation{Space Telescope Science Institute, 3700 San Martin Drive, Baltimore, MD 21218, USA}

\author[0000-0002-0806-168X]{Linda J. Smith}
\affiliation{Space Telescope Science Institute, 3700 San Martin Drive, Baltimore, MD 21218, USA}

\author[0000-0002-0986-4759]{Monica Tosi}
\affiliation{INAF - Osservatorio di Astrofisica e Scienza dello Spazio di Bologna, via Piero Gobetti 93/3, 40129 Bologna, Italy}

%% Note that the \and command from previous versions of AASTeX is now
%% depreciated in this version as it is no longer necessary. AASTeX 
%% automatically takes care of all commas and "and"s between authors names.

%% AASTeX 6.31 has the new \collaboration and \nocollaboration commands to
%% provide the collaboration status of a group of authors. These commands 
%% can be used either before or after the list of corresponding authors. The
%% argument for \collaboration is the collaboration identifier. Authors are
%% encouraged to surround collaboration identifiers with ()s. The 
%% \nocollaboration command takes no argument and exists to indicate that
%% the nearby authors are not part of surrounding collaborations.

%% Mark off the abstract in the ``abstract'' environment. 
\begin{abstract}

Young star clusters emerging from their natal molecular clouds are key sites of stellar feedback in galaxies. Inferring their physical properties is essential for constraining the demographics of emerging star clusters across different galactic environments. Here we present a spectral energy distribution (SED) fitting analysis of the star cluster population younger than 10~Myr in M51, M83, NGC~628, and NGC~4449 from the FEAST survey, using the {\tt slug} code. {\tt Slug} accounts for the stochastic sampling of the stellar initial mass function and includes emission from pre-main-sequence stars, both of which are generally neglected in widely used deterministic codes. 
Our results confirm an evolutionary sequence of emergence, as clusters with associated ionized hydrogen (Pa$\alpha$) and polycyclic aromatic hydrocarbon (PAH) emission become progressively optically exposed due to stellar feedback. We additionally recover an age difference between clusters with associated PAH emission and those that have already cleared their surrounding PAHs. Compared with deterministic SED fitting codes, {\tt slug} yields higher stellar masses for star clusters with previously fitted deterministic masses below $\approx 10^4$ M$_{\odot}$, and generally younger ages. Finally, the emission from pre-main-sequence stars, which contributes up to 30--50\% of the NIR flux at the youngest ages, may explain part of the NIR excess previously reported with deterministic approaches that do not account for this component. Future stochastically sampled star cluster models that incorporate PAH and dust emission will enable even tighter constraints on star cluster demographics.

\end{abstract}

%% Keywords should appear after the \end{abstract} command. 
%% The AAS Journals now uses Unified Astronomy Thesaurus concepts:
%% https://astrothesaurus.org
%% You will be asked to selected these concepts during the submission process
%% but this old "keyword" functionality is maintained in case authors want
%% to include these concepts in their preprints.

%% From the front matter, we move on to the body of the paper.
%% Sections are demarcated by \section and \subsection, respectively.
%% Observe the use of the LaTeX \label
%% command after the \subsection to give a symbolic KEY to the
%% subsection for cross-referencing in a \ref command.
%% You can use LaTeX's \ref and \label commands to keep track of
%% cross-references to sections, equations, tables, and figures.
%% That way, if you change the order of any elements, LaTeX will
%% automatically renumber them.
%%
%% We recommend that authors also use the natbib \citep
%% and \citet commands to identify citations. The citations are
%% tied to the reference list via symbolic KEYs. The KEY corresponds
%% to the KEY in the \bibitem in the reference list below. 

\section{Introduction} \label{sec:intro}

Young star clusters (YSCs) represent a unique laboratory to investigate the impact of star formation and stellar feedback on the interstellar medium (ISM) of galaxies from low \citep[e.g.,][]{Povich07,Grasha18,DellaBruna22,Linden24,Guarcello25} to high redshifts \citep[e.g.,][]{Vanzella23,Adamo24,Abdurro25}. Since most stars form in clustered systems \citep{Lada03}, a complete understanding of star formation in galaxies requires both theoretical and observational insights into the evolution of YSCs and the interplay between stellar feedback and the ISM during the short lifetimes ($<10$~Myr) of massive stars. These massive stars are the primary drivers of stellar feedback through photoionization, radiation pressure, stellar winds, and supernovae \citep[e.g.,][]{Mcleod21,Menon22,Grudic22,Andersson24,Wainer26}.
During the early phases of their formation, YSCs remain embedded within dense filamentary clouds of gas and dust. Stellar feedback from massive stars strongly impacts the surrounding material by dispersing the gas on timescales of 4--8~Myr, depending also on the physical properties of the YSCs \citep{Pedrini24,Whitmore25,Ramambason26,Pedrini26}. In the Milky Way, we observe several examples of YSCs associated with emission from surrounding H\,\textsc{ii} regions and photo-dissociation regions \citep[PDRs,][]{Hollenbach99,Churchwell06}, revealing in great detail the interplay between stellar populations and the mix of gas and dust \citep[e.g.,][]{Deharveng09,Kendrew12,Berne22,Anastasopoulou24,Guarcello25,Reiter25}. In these nearby systems, individual stars can be resolved and cluster properties estimated through isochrone fitting methods \citep[e.g.,][]{Figer99,Hunt23}. However, our position within the Galaxy, and limitations due to confusion, hinder our ability to investigate entire populations of clusters across the Galactic disk as well as in different galactic environments.

In nearby galaxies within the Local Volume (distance $< 11$ Mpc, \citealt{Lee11}), the advent of space-based facilities such as the Hubble and James Webb Space Telescopes (HST and JWST) has opened new possibilities for studying extragalactic star clusters. The unprecedented sensitivity and resolution of these telescopes have allowed us to map thousands of YSCs across the disks of many nearby galaxies at the parsec-scale resolution required to spatially resolve individual clusters \citep[e.g.,][]{Calzetti15,Johnson16,Adamo17,Messa18a,Johnson22,Whitmore23,Thilker25,Barnes26}. Moreover, the broad range of filters available with instruments such as NIRCam onboard JWST enables the detection of hydrogen recombination lines and polycyclic aromatic hydrocarbons (PAHs), which are direct tracers of H$\,$\textsc{ii} regions and PDRs surrounding emerging YSCs \citep[eYSCs,][]{Rodriguez23, Linden24,Pedrini24, Rodriguez25,Knutas25,Graham25}.

However, outside the Local Group, resolving individual stars within YSCs becomes impossible, and the estimation of their physical properties relies on spectral energy distribution (SED) fitting of the integrated light emitted by a given star cluster. Therefore, developing SED fitting tools capable of constraining the physical properties of YSCs (e.g., age, stellar mass, and extinction) with a high level of confidence is a key aspect in determining YSC demographics in galaxies.

In recent years, several studies have attempted to improve SED fitting techniques for unresolved YSCs and star-forming regions by incorporating all the physical components required to model the light of star clusters, from the ultraviolet (UV) wavelengths probed by HST to the infrared (IR) regime observed by JWST \citep[][among many others]{Pedrini24,Levy24,Aromal25,Whitmore25,Henny25,Chandar26,Hannon26}. More specifically, SED fitting codes such as \texttt{cigale} \citep{Noll09,Boquien19} allow us to model the emission from YSCs through stellar and nebular components and, in the case of dusty eYSCs, even dust emission arising from the clusters and their surroundings \citep{Fensch19,Turner21,Hassani23,Graham25,Pedrini25,Linden26}. However, these codes were primarily designed to successfully fit the integrated emission of unresolved galaxies, or large portions of them, rather than the parsec scales required to resolve individual star clusters.

At cluster scales, several limitations may affect the performance of these codes. The first limitation concerns the treatment of stellar populations. In particular, \texttt{cigale}, and most of the fitting routines used to do SED fitting of star clusters, adopt a deterministic approach, in which the total stellar mass inferred from the SED is obtained by scaling a single stellar population model with a fully sampled initial mass function (IMF). While this assumption is robust for massive stellar populations with $M_* > 10^{4-5}$~M$_{\odot}$, stochastic IMF sampling effects become increasingly important toward lower masses and require careful treatment \citep{Barbaro77,Cervino04,Fouesneau10}. The extent to which the IMF can be treated as being stochastically sampled has been the subject of longstanding discussion \citep[e.g.,][]{Gjergo26,Zinnkann26}, although observational studies have provided evidence for stochastic sampling in low-mass stellar populations \citep[e.g.,][]{Jung23}. 
In the last decade, several studies have shown that the stellar masses of eYSCs and YSCs in local galaxies generally range between $10^2$ and $10^5$~M$_{\odot}$ \citep[e.g.,][]{Chandar10,Adamo17,Messa18a,Cook19,Hassani23, Knutas25}, making this issue particularly relevant for SED fitting analyses. Moreover, at the physical scales of YSCs and star-forming regions, stellar emission and feedback tracers may not always be co-spatial due to gas expansion \citep[e.g.,][]{Henny25}. In this case, the energy-balance principle adopted in codes such as {\tt cigale} may no longer be valid, as the reprocessed emission from young stars may fall outside the photometric aperture used in the analysis of star clusters.

 Over the past few years, the Feedback in Emerging extrAgalactic Star clusTers (FEAST) program has characterized the emerging phase of YSCs in several nearby galaxies by combining HST and JWST observations. \cite{Knutas25} and \cite{Pedrini26} estimated the emergence timescales by counting the fractions of clusters at different evolutionary stages in the first 10 Myr, finding that the clusters emerge on timescales of 4--8 Myr depending on their stellar mass content. \citet{Pedrini25} and \citet{Linden26} produced catalogs of ages, masses, and
extinctions for thousands of eYSCs in M51, M83, NGC~628, and NGC~4449 using
{\tt cigale}, finding masses of $10^2$--$10^5\,M_\odot$ for ages $\lesssim$ 10~Myr and average nebular extinctions $E(B-V)$ of about 1~mag. These studies also identified two main limitations of the deterministic approach. First, most eYSCs have masses below $10^4\,M_\odot$, where stochastic sampling of the IMF is expected to affect the inferred properties. Second, \citet{Pedrini25} found a NIR flux excess in young eYSCs that cannot be reproduced by the {\tt cigale} models, and suggested that it may arise from stellar and dust components not included in the models, such as pre-main-sequence (PMS) stars and hot dust around individual young stellar objects. They concluded that an SED fitting framework including these components is needed to obtain more reliable physical properties for these young objects.

 In this paper, we address both limitations by revisiting the deterministic SED analysis of the FEAST eYSCs presented in \citet{Pedrini25} with the stochastic stellar population synthesis code {\tt slug} \citep[Stochastically Lighting Up Galaxies,][]{daSilva12,Krumholz15}.
 
The {\tt slug} code is designed to simulate the stellar and nebular emission from entire populations of star clusters, explicitly accounting for stochastic sampling of the IMF in single clusters, and to use these simulated libraries within a Bayesian framework to infer the physical properties of observed YSCs. \texttt{Slug} has been used for SED fitting analyses of optically selected star clusters and star-forming regions in local galaxies \citep[e.g.,][]{Krumholz15b,DellaBruna22,Rowland24}, but has not yet been applied to large samples of eYSCs associated with ionized gas and PAH emission.

Here, we investigate the performance of \texttt{slug} in fitting the emission from eYSCs, with particular emphasis on the impact of stochastic IMF sampling on the inferred cluster properties. We also compare the results obtained with \texttt{slug} to those presented by \cite{Pedrini25} using \texttt{cigale}. This comparison is particularly relevant because the two codes adopt different approaches to modeling young stellar populations. In particular, \texttt{slug} accounts for stochastic IMF sampling and includes the contribution from PMS stars, not included in \texttt{cigale}. Moreover, while both codes model stellar and nebular emission, only \texttt{cigale} includes dust-reprocessed IR emission. For this reason, the {\tt slug} analysis focuses on the wavelength range below 3~$\mu$m, which is dominated by stellar and nebular emission \citep{Goudfrooij21}.

After presenting the observational data and cluster catalogs in Sec.~\ref{sec:data}, we describe the adopted \texttt{slug} framework for modeling the emission from eYSCs in Sec.~\ref{sec:slug}. The inferred cluster properties are presented in Sec.~\ref{sec:res}. In Sec.~\ref{sec:discussion}, we compare our results with those of \cite{Pedrini25} and discuss the implications of the different modeling approaches. Finally, we summarize our conclusions in Sec.~\ref{sec:conc}.

\section{Data and catalogs} \label{sec:data}

JWST NIRCam observations of the nearby galaxies M51, M83, NGC~628, and NGC~4449 are part of the FEAST program (PI Adamo, GO 1783) and were acquired between January 2023 and June 2024. A detailed description of the data reduction procedures and the creation of continuum-subtracted images for Pa$\alpha$ (1.87~$\mu$m) and the 3.3~$\mu$m PAH feature is provided in \cite{Pedrini24,Gregg24,Knutas25,Pedrini25}.
Additionally, HST archival UV–optical observations were retrieved from the Mikulski Archive for Space Telescopes (MAST) and reduced using standard procedures. Each galaxy was observed with the following NIRCam filters: F115W, F150W, F187N, F200W, F300M (F277W for NGC 628), F335M, F405N, and F444W. For the HST ACS and WFC3 instruments, slightly different filter sets were used across the four galaxies (see Table~2 of \citealt{Pedrini25} for a complete overview). Nevertheless, all galaxies include the following filters: F275W, F336W, F435W/F438W, F555W, F814W, and the H$\alpha$ tracer narrow-band filter F658N (or F657N).

\subsection{eYSC catalogs}\label{sec:eysc}
An in-depth overview of the characterization of the eYSC catalogs is provided in \cite{Pedrini25}. In short, eYSCs are identified as compact and bright emission regions in the Pa$\alpha$ and 3.3~$\mu$m PAH maps. We construct catalogs of visually identified sources, for which we perform aperture photometry in all available HST and JWST filters. For the nearest targets, NGC~4449 and M83, we adopt an aperture radius of 5 pixels (corresponding to $\sim$3.9 and $\sim$4.6 pc, respectively), while for M51 and NGC 628 we use apertures of 4 pixels (corresponding to $\sim$5.8 and $\sim$7.8 pc, respectively). Local background corrections are applied by subtracting the mode of annular apertures centered on the source positions, with inner and outer radii of 7 and 9 pixels for NGC 4449 and M83, and 6 and 8 pixels for M51 and NGC 628. 
Using a matching criterion of 4 pixels, eYSCs exhibiting compact and bright emission in both the Pa$\alpha$ and 3.3~$\mu$m PAH maps are referred to as eYSCI. In contrast, eYSCII sources still exhibit compact emission in Pa$\alpha$ but show a diffuse 3.3~$\mu$m PAH morphology. In this work, we include only eYSCI and eYSCII sources with S/N $>3$ in all eight NIRCam bands, to select clusters with a well detected NIR stellar continuum and to include the same populations of eYSCs analyzed in \cite{Pedrini25}. The condition on the F335M filter may potentially exclude eYSCs with no or little 3.3~$\mu$m PAH emission. However, we note that the retrieved number of clusters remains mostly unchanged if we do not impose an S/N requirement for this filter. This selection yields 1707, 1087, 784, and 249 eYSCI sources, and 830, 451, 581, and 265 eYSCII sources in M51, M83, NGC 628, and NGC 4449, respectively.

\subsection{HST YSC catalogs} \label{sec:oysc}
To provide a complete view of the YSC populations across the four FEAST galaxies, we use the population of UV-optically selected YSCs identified with HST. This cluster class is described in \cite{Pedrini25}; clusters are selected as bright, compact sources in the F555W filter with morphological classifications of 1, 2, or 3, located within the FEAST JWST field of view \citep{Grasha15,Adamo17,Messa18a,Whitmore20,Linden22,Knutas25}. Using the positions of these clusters, we performed aperture photometry, estimated the local sky background, and applied aperture corrections following the same procedure described in Sec.~\ref{sec:eysc} for the eYSCs.

In the context of the emergence process, our main analysis focuses on optical clusters younger than 10 Myr (hereafter oYSCs),  although the {\tt slug} fits are performed on the full optical sample, from which the oYSCs are selected (Sec.~\ref{sec:slugFitoYSC}). This threshold is chosen to provide a complete view of the cluster population younger than 10 Myr (i.e., eYSCs + oYSCs), since eYSCs are still associated with ionized gas emission and are therefore, by selection, younger than $\sim$10 Myr. In \cite{Pedrini26}, we showed that the general properties of oYSCs and the associated emergence timescales remain unchanged when adopting slightly shorter or longer age thresholds (e.g., 7 or 15 Myr).

\section{SLUG framework} \label{sec:slug}

In this analysis, we use the SPS code \texttt{slug} to construct libraries of simulated clusters, which are then used to infer the physical properties of our sample of observed eYSCs. While the characteristics of \texttt{slug} are similar to those of other existing SPS codes (e.g., \texttt{yggdrasil}, \citealt{Zackrisson11}, \texttt{starburst99}, \citealt{Leitherer99}, and {\tt BC03}, \citealt{Bruzual03}), the uniqueness of this framework lies in its treatment of stellar population properties as probability density functions (PDFs), from which users can draw samples via Monte Carlo simulations. Examples of such functions include the IMF and the  PDFs of cluster stellar masses and ages. Moreover, the visual extinction $A_{\rm V}$ can also be drawn from a PDF and applied to the stellar and nebular emission of each cluster\footnote{Full documentation for \texttt{slug} can be found at \url{https://slug2.readthedocs.io/en/latest/intro.html}}.

For cluster analysis, \texttt{slug} is structured around two main frameworks. In the first step, \texttt{slug} generates a library of $n$ simulated clusters, where the inputs describing stellar population functions, isochrones, extinction, and nebular emission are defined by the user. Subsequently, the code uses the photometric properties of an observed sample of star clusters to perform a Bayesian search within this library, thereby inferring posterior probability distributions for the age, mass, and extinction of the observed clusters.

\subsection{Libraries for eYSCs} \label{sec:slugLib}
In this step, our goal is to simulate libraries of star clusters whose demographics fully represent those of the observed eYSC samples. For an individual star cluster, its total stellar mass at birth is drawn stochastically from a PDF. Here, we adopt a flat PDF in log mass between $50$ and $10^7$ M$_{\odot}$, so that each dex in mass contains approximately the same number of simulated clusters. 

Subsequently, {\tt slug} populates each cluster by sampling stars from a \cite{Chabrier03} IMF, with masses ranging from 0.08 to 120 M$_{\odot}$, until the target total stellar mass is reached. To approximate the sampled mass to the target mass, we adopt the default \texttt{STOP\_NEAREST} condition, which includes the last sampled star only if doing so minimizes the difference between the actual and target masses. Other sampling conditions are discussed in \citet{Krumholz15}.
We note that, although the young clusters considered here are probably affected by mass segregation \citep{Hillenbrand98,Kirk11,Pang13}, the total mass function within our photometric aperture is expected to remain close to the Chabrier slope.
The spectrum of each star, and thus of the entire cluster, as well as its time evolution, are computed using MIST stellar tracks \citep[][including rotation with $v_{\rm ZAMS}$/$v_{\rm crit} = 0.4$]{Choi16}, while stellar atmospheres are taken from \texttt{starburst99}. Nebular emission is computed with \texttt{CLOUDY} \citep{Ferland13}, assuming an ionization parameter of $\log U = -2.5$, number density of 10$^2$ cm$^{-3}$, and a fraction of ionizing photons of 0.73 (i.e., 73\%) producing nebular emission (following \citealt{Krumholz15b}). The resulting spectra are then convolved with the HST and JWST filter sets described in Sec.~\ref{sec:data} to enable direct comparison with the observed photometric data.

To produce synthetic photometric data of eYSCs comparable to the observations in our FEAST galaxies, we generate two main libraries, each containing $10^6$ simulated clusters, with solar and 40\% solar metallicity, the latter to better reproduce the observed metallicity of NGC 4449 \citep{Pilyugin15}.

For each cluster, we assign a single age drawn from a flat probability density function (PDF), $\frac{dN}{dt} \propto 1$, between 0.5 and 10 Myr. Following the same approach, we assign extinction $A_{\rm V}$ by drawing from a flat PDF ranging from $A_{\rm V} = 0$ to 15 mag, consistent with the range of values found in \cite{Pedrini25} and comparable to the range used in the {\tt cigale} grid. We adopt a Milky Way extinction law \citep{Fitzpatrick99}. Assuming $R_{\rm V} = 3.1$, this choice allows for cluster samples with $E(B-V)$ values up to $\sim 5$.
Previous studies have shown that the nebular component of star clusters and star-forming regions can suffer higher extinction than the stellar component \citep{Calzetti94,Kreckel13}. We therefore model the nebular extinction $A_{\rm V, neb}$ by applying a multiplicative factor $f_{\rm corr}$ drawn from a uniform distribution between 1 and 2.5, such that $A_{\rm V, neb} = f_{\rm corr}\,A_{\rm V}$. The range of values has been chosen to match the observational constraints discussed above and to reproduce the grid explored in a similar work using the \texttt{cigale} fitting code \citep{Pedrini25,Linden26}. An overview of the main parameters adopted to construct the \texttt{slug} libraries and the \texttt{cigale} grids is presented in Tab.~\ref{tab:parameters}.

\begin{deluxetable*}{llll}
\label{tab:parameters}
\tabletypesize{\scriptsize}
\tablecaption{Parameters used in the \texttt{slug} libraries and the \texttt{cigale} grids. The \texttt{cigale} grids are presented for two cases: {\tt cigale4slug}, designed to match as closely as possible the {\tt slug} libraries, and the fiducial grid adopted in \cite{Pedrini25}.
The extinction is parameterized differently in the two codes: {\tt slug} samples the
stellar extinction $A_{\rm V}$, from which the nebular extinction is derived as
$f_{\rm corr} \times A_{\rm V}$, while {\tt cigale} takes the nebular color excess
$E(B-V)_{\rm lines}$ as input, with the stellar extinction set by {\tt E\_BV\_factor} $\equiv 1/f_{\rm corr}$. For each code, the derived quantities are given
in the corresponding row.} For each galaxy, the HST filters used in this work are listed in Tab.~B2.
\tablenum{1}
\tablehead{\colhead{} & \colhead{{\tt slug}} & \colhead{{\tt cigale4slug}} & \colhead{{\tt cigale} in \cite{Pedrini25}}}

\startdata
{\bf Filters} & HST and F115W, F150W, & HST and F115W, F150W, & HST and F115W, F150W, \\
 & F187N, F200W & F187N, F200W & F187N, F200W, F300M \\
 & & & F335M, F405N, F444W \\
{\bf Stellar Population} & MIST \citep{Dotter16,Choi16} & \cite{Bruzual03} & \cite{Bruzual03} \\
 & \texttt{starburst99} stellar atmospheres & & \\
{\bf Age} & 0.5 to 10 Myr & 1 to 10 Myr & 1 to 10 Myr \\
 & (drawn from uniform PDF) & (step 1 Myr) & (step 1 Myr) \\
{\bf IMF} & \cite{Chabrier03} & \cite{Chabrier03} & \cite{Chabrier03} \\
{\bf metallicity} & Z$_{\odot}$ (0.4~Z$_{\odot}$ for NGC~4449) & Z$_{\odot}$ (0.4~Z$_{\odot}$ for NGC~4449) & Z$_{\odot}$ (0.4~Z$_{\odot}$ for NGC~4449) \\
{\bf logU} & -2.5 &  -2.5 & -3.5, -3.0, -2.5, -2.0 \\
{\bf $n_{\rm e}$} & 100 cm$^{-3}$ & 100 cm$^{-3}$ & 10, 100 cm$^{-3}$ \\
{\bf $f_{\rm esc}$} & 0.27 & 0.27 & 0.01, 0.1, 0.2, 0.3, \\
 & &  & 0.4, 0.5, 0.6 \\
{\bf $f_{\rm dust}$} & - & 0.0 & 0.01, 0.1, 0.2, 0.3 \\
{\bf $E(B-V)_{\rm lines}$} & - & 0.01, 0.1 to 5.0 (step 0.1) & 0.01, 0.1 to 5.0 (step 0.1) \\
{\bf $A_{\rm V}$} & 0 to 15 mag & - & - \\
 & (drawn from uniform PDF) & & \\
{\bf $f_{\rm corr}$} & 1 to 2.5 & 1.0, 1.25, 1.66, 2, 2.5 & 1.0, 1.25, 1.66, 2, 2.5 \\
 & (drawn from uniform PDF) & & \\
{\bf Extinction law} & Milky Way & Milky Way & Milky Way \\
 & \citep{Fitzpatrick99} & \citep{Cardelli89} & \citep{Cardelli89} \\
{\bf $R_{\rm V}$} & 3.1 & 3.1 & 3.1 \\
{\bf $q_{\rm PAH}$} & - & - & 0.47, 1.12, 1.77, 2.50, \\
 & & & 3.19, 3.90, 4.58 \\
{\bf $U_{\rm min}$} & - & - & 0.3, 0.5, 0.7, 1.0 \\
{\tt alpha} & - & - & 2.0 \\
{\tt gamma} & - & - & 0.01, 0.05, 0.1, 0.5 \\
\enddata

\end{deluxetable*}

\begin{figure*}[htb!]
    \centering
    \includegraphics[width = 1.0\textwidth]{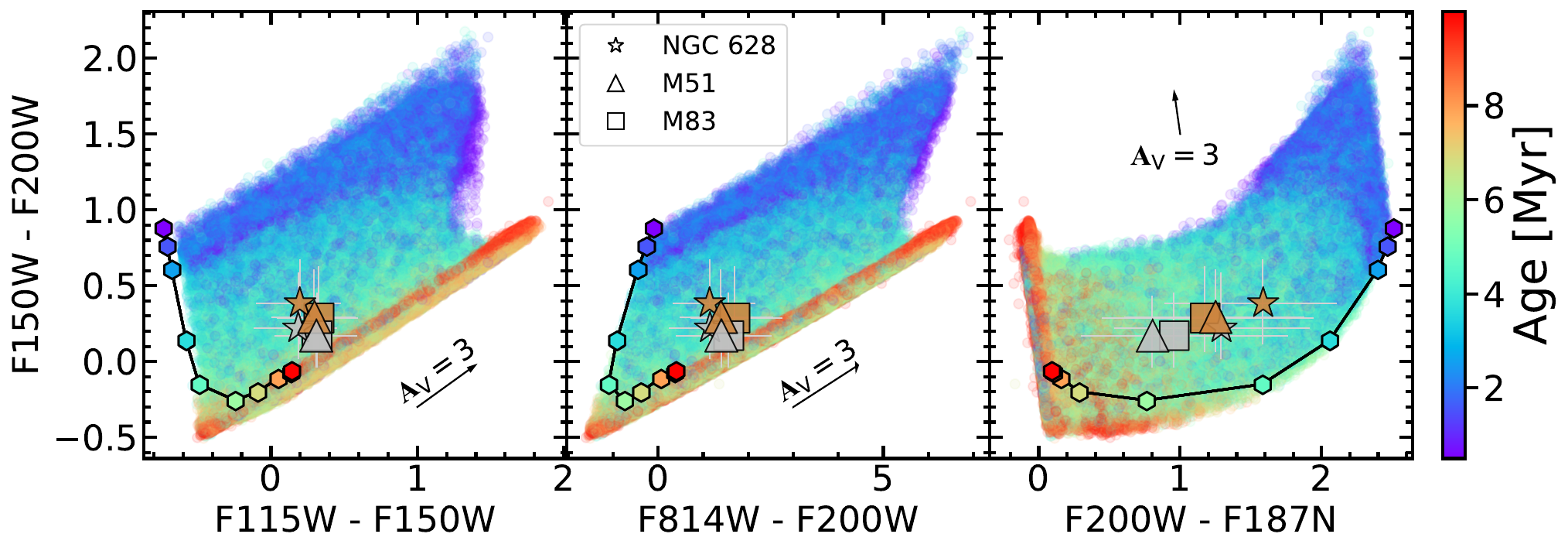}
    \caption{Color-color diagrams comparing our model library at solar metallicity and observed eYSCs in M51, M83, and NGC 628, for combinations of colors in the NIR. In all the three panels, on the y-axis we plot the F150W - F200W, tracer for stellar ages in the first 10 Myr. Filled circles represent a random subsample (10\%) of the total 10$^6$ simulated clusters, and are color-coded by cluster age. The track of filled hexagons, color-coded by cluster ages and connected by solid black lines, is extracted from the {\tt cigale} SED fitting code considering stellar and nebular emission only, with analogous parameters adopted to generate the {\tt slug} libraries. Gold and gray markers represent the median observed colors for the sample of eYSCI and eYSCII in M51, M83 and NGC 628, where different markers correspond to different galaxies. Error bars show the 16th-84th percentiles of each distribution. The extinction vector is computed from \cite{Fahrion23}.}
    \label{fig:library_solar}
\end{figure*}

\begin{figure*}[htb!]
    \centering
    \includegraphics[width = 1.0\textwidth]{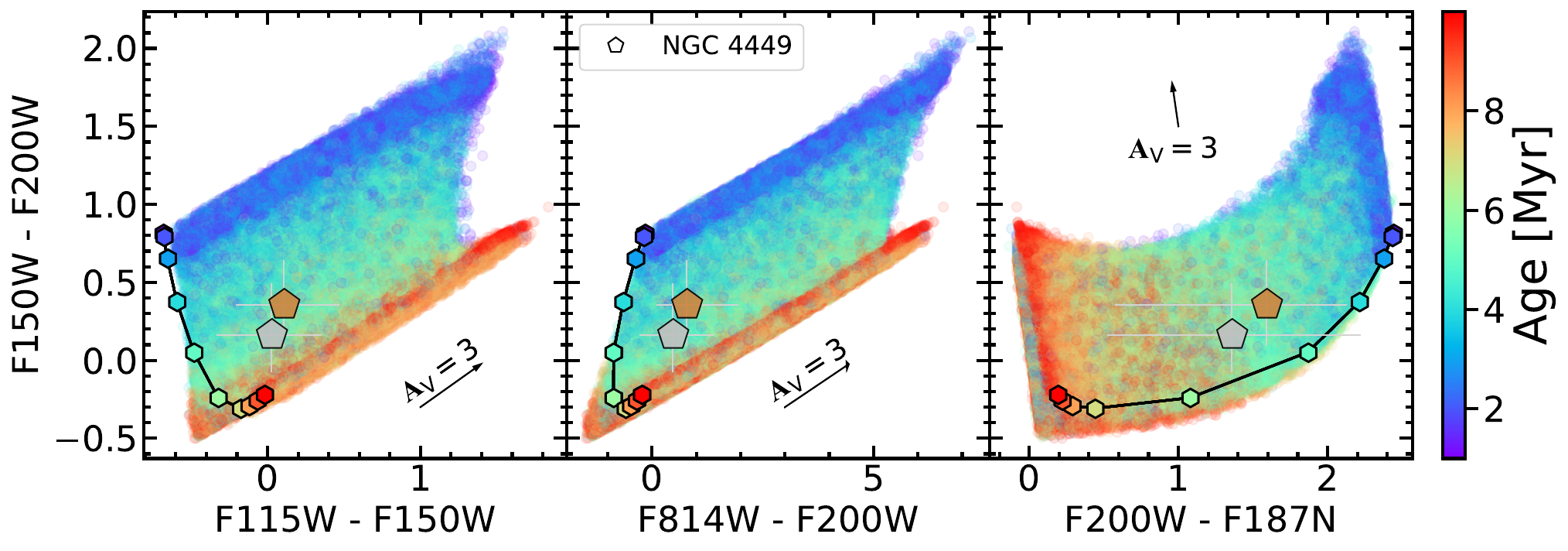}
    \caption{Same as Fig.~\ref{fig:library_solar}, but for NGC~4449 and 40\% metallicity.}
    \label{fig:library_subsolar}
\end{figure*}

Once age, mass, and reddening are drawn, \texttt{slug} computes the stellar and nebular photometric properties of each simulated star cluster. The two libraries are shown in Fig.~\ref{fig:library_solar} and Fig.~\ref{fig:library_subsolar} for the solar and 40\% solar metallicity case, respectively, for different combinations of NIR colors. For illustrative purposes only, we present a random subsample (10\%) of the total simulated library of one million clusters, color-coded by cluster age between 0.5 and 10 Myr.
Overplotted on each panel, we also show a single evolutionary track extracted from \texttt{cigale}, assuming stellar and nebular parameters consistent with \texttt{slug} and no extinction, with each age step color-coded in the same way as the simulated library. The gold and gray symbols represent the median colors of the eYSCI and eYSCII populations for each galaxy, respectively. The right panels of Fig.~\ref{fig:library_solar} and Fig.~\ref{fig:library_subsolar} trace the excess in Pa$\alpha$ emission from the F187N filter in the x-axes. We recover the evolutionary sequence from eYSCI to eYSCII already discussed in \cite{Pedrini26} for a slightly different color combination.

\begin{figure*}[htb!]
    \centering
    \includegraphics[width = 1.0\textwidth]{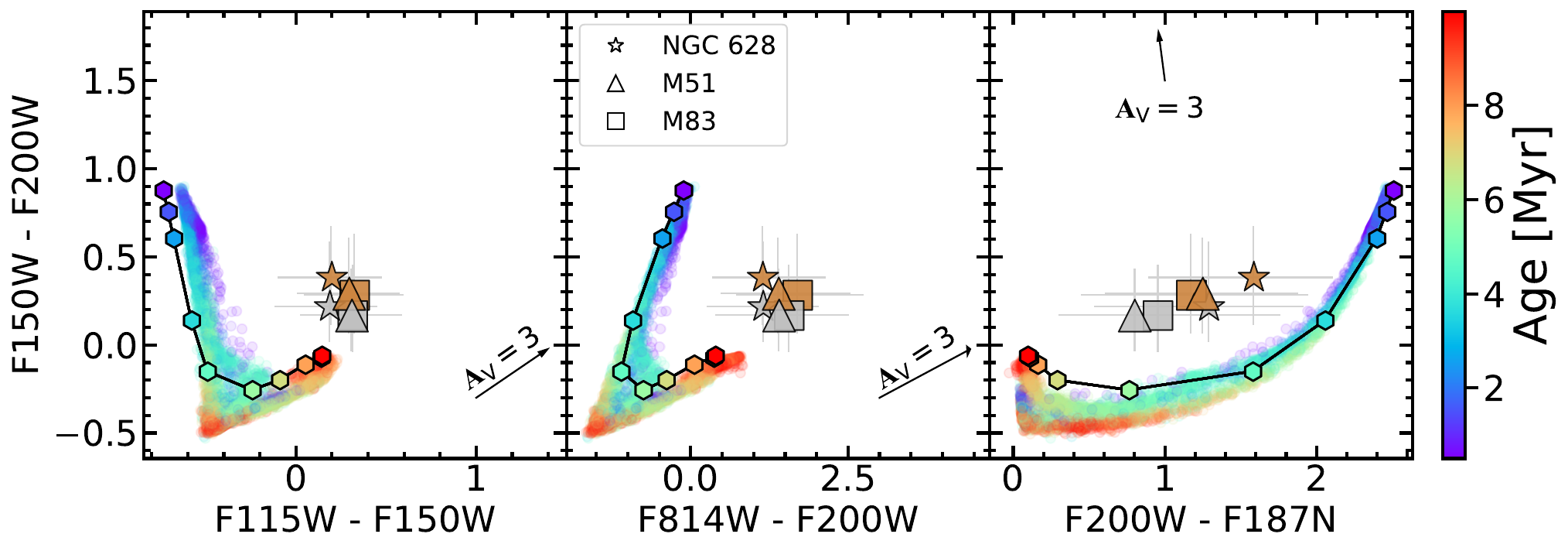}
    \caption{Same as Fig.~\ref{fig:library_solar}, but for simulated clusters with extinction $A_{\rm V} < 0.1$. For {\tt slug} realizations with similar ages, stochastic effects produce large variations in their NIR colors, compared to fixed hexagons of the deterministic tracks.}
    \label{fig:library_solar_noAV}
\end{figure*}

Although different color combinations exhibit distinct evolutionary features, the combined effects of extinction in the \texttt{slug} libraries (as indicated by the reddening arrow) and stochastic IMF sampling are evident in the scatter of points around each age step of the track. As already discussed in \cite{Pedrini25}, stochasticity affects the NIR colors of eYSCs, introducing variations of up to a few dex. To better visualize the impact of stochastic effects on the color-color diagrams and exclude the color variation due to reddening, in Fig.~\ref{fig:library_solar_noAV} we additionally show the full \texttt{slug} library at solar metallicity for clusters with extinction $A_{\rm V} < 0.1$. This figure demonstrates that, for stellar populations of a given age, stochasticity can strongly affect their NIR colors. This is illustrated in the figure by the fact that {\tt slug} simulated clusters of similar ages can have substantially different NIR colors from the single-age hexagon on the deterministic track at similar ages.

%Moreover, focusing on the right panels of Fig.~\ref{fig:library_solar} and Fig.~\ref{fig:library_subsolar}, where the x-axis traces the excess in Pa$\alpha$ emission from the F187N filter, we recover the evolutionary sequence from eYSCI to eYSCII already shown in \cite{Pedrini26} for a slightly different color combination.

\subsection{SED fitting} \label{sec:slugFit}

In \texttt{slug} we apply the {\tt cluster\_slug} framework to perform Bayesian SED fitting. A detailed overview of this suite can be found in \cite{Krumholz15}. For each cluster, \texttt{cluster\_slug} takes as input the photometric data and associated uncertainties and performs a Bayesian search within the simulated libraries (Sec.~\ref{sec:slugLib}), returning the marginalized posterior probability distributions for stellar mass, age, and extinction (see \citealt{Krumholz15} for more details on the Bayesian inference). The posteriors are evaluated on parameter grids (log(mass[M$_{\odot}$]), log(age[yr]), $A_{\rm V}$[mag]) whose boundaries are defined by the simulated libraries. In this analysis, we apply flat priors on the log(mass), age and extinction PDFs. \cite{Krumholz15b} discuss that adopting different priors for mass and age does not affect our posteriors, in the cluster mass and age range we are considering in this work. We also tested different priors and reached the same conclusion.
We use the solar-metallicity library to fit eYSCI and eYSCII in M51, M83, and NGC 628, while the sub-solar metallicity library is used for the analysis of the clusters in the dwarf galaxy NGC 4449.
Since \texttt{slug} does not include emission of dust and PAH in its modeling, we restrict the fit to photometric bands up to and including the JWST F200W filter (centered at 2~$\mu$m), where the spectrum is dominated primarily by stellar and nebular emission \citep{Draine07}. In our analysis, photometric measurements with S/N $< 3$ are discarded from the fit, and upper limits are not included. 

For a stochastic model such as {\tt slug}, a measure of the goodness of fit is defined slightly differently than for deterministic models. In a deterministic model like {\tt cigale}, the reduced $\chi^2$, $\chi^2_{\rm red}$, quantifies how likely the observed deviations are, under the hypothesis that the best-fitting model is correct and that the residuals arise solely from observational errors. In a probabilistic model, there is no one-to-one mapping from a given set of model parameters (mass, age, extinction) to predicted outputs, since each stochastic realization of the IMF produces a different SED, so that the same parameters can yield a broad range of photometry. In {\tt slug}, a metric for the goodness of fit is therefore provided by the normalized photometric distance between the observed cluster and the nearest simulated cluster in the library \citep{Krumholz15b}: \begin{equation}
     D_{\rm Norm} = \sqrt{\frac{1}{N} \sum_{j}
  \left( \frac{M_{F_j,{\rm obs}} - M_{F_j,1}}{\Delta M_{F_j,{\rm obs}}} \right)^{2}} 
\end{equation}
 where $M_{F_j,{\rm obs}}$ is the observed magnitude of a given filter $F_j$, $M_{F_j,1}$ is the magnitude of the nearest simulated cluster in the library in the same filter $F_j$, $\Delta M_{F_j,{\rm obs}}$ is the photometric error, and the sum runs over the $N$ filters in which the cluster is detected. $D_{\rm Norm}$ indicates whether the library contains realizations that are photometrically close to the observed cluster.

\begin{figure}[htb!]
    \centering
    \includegraphics[width = 1.0\columnwidth]{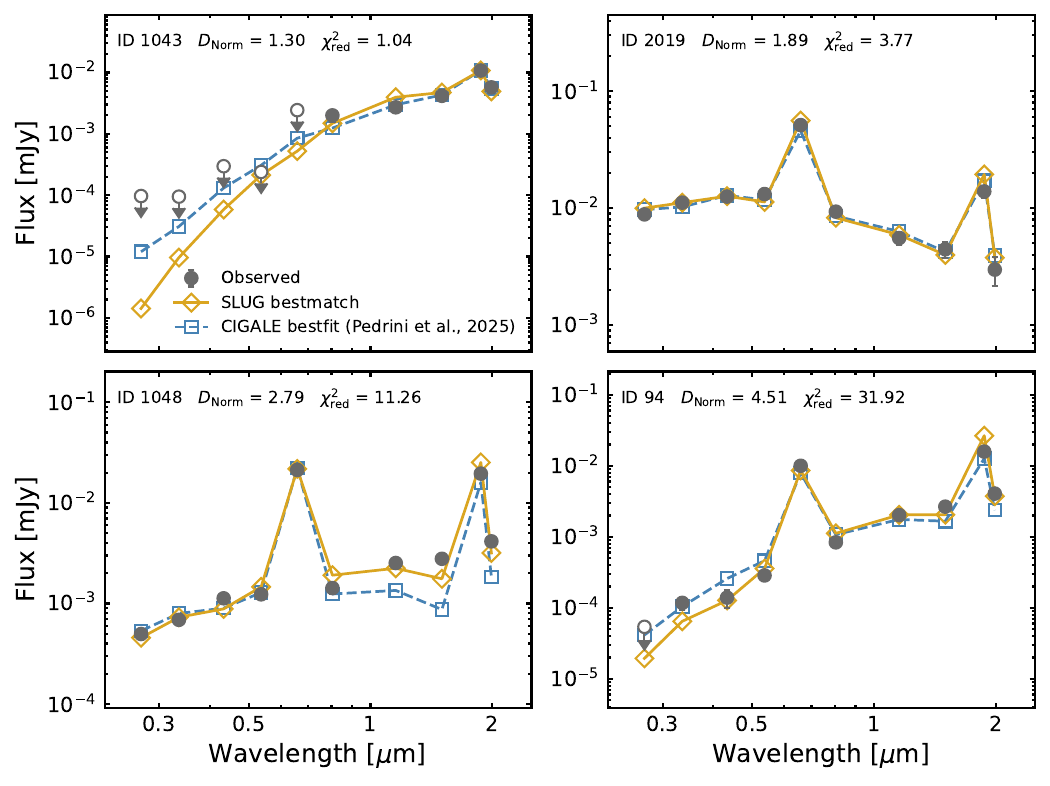}
    \caption{Observed photometry (black circles) of four randomly selected eYSCI clusters in M51, ordered by increasing $D_{\rm Norm}$ (and $\chi^2_{\rm red}$) from top left to bottom right, compared with the photometry of the nearest {\tt slug} library matched cluster (golden diamonds) and of the best-fit {\tt cigale} model from \citet{Pedrini25} (blue squares), between 0.2 and 2~$\mu$m. The cluster ID, $D_{\rm Norm}$ and $\chi^2_{\rm red}$ values of each cluster are reported in the corresponding panel. Upper limits (S/N $<3$) are shown as empty black circles with downward arrows; they are included in the {\tt cigale} fit but not in the {\tt slug} analysis. }
    \label{fig:best_vs_match}
\end{figure}

To qualitatively show how {\tt slug} and {\tt cigale} reproduce the observed photometry, Fig.~\ref{fig:best_vs_match} compares the observed SEDs between 0.2 and 2~$\mu$m of four eYSCI clusters in M51 with the model photometry from the two codes. The clusters were selected to show increasing bins of $D_{\rm Norm}$ and of $\chi^2_{\rm red}$. Golden diamonds show the photometry of the nearest {\tt slug} library realization, i.e.\ the model used to compute $D_{\rm Norm}$, while blue squares show the best-fit {\tt cigale} model from \cite{Pedrini25}. The nearest matches illustrate that the library contains realizations closely reproducing the observed SEDs across the full wavelength range, even for the cluster with the highest $D_{\rm Norm}$ in this set. In these examples, the largest difference between the two codes appears in the NIR bands of the cluster in the bottom-left panel, where the {\tt cigale} best-fit model under-predicts the observed fluxes while the {\tt slug} match follows them more closely. This cluster belongs to the young, low mass subset of eYSCs showing a NIR excess in \citet{Pedrini25}, suggesting that the stochastic approach adopted in {\tt slug} may mitigate this excess, a possibility we examine further in Sec.~\ref{sec:pms}.

\begin{figure}[htb!]
    \centering
    \includegraphics[width = 1.0\columnwidth]{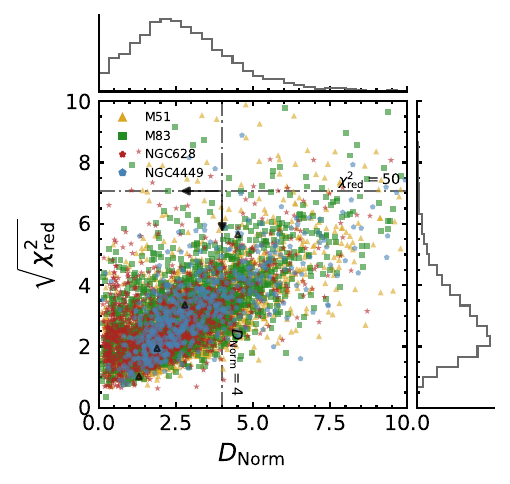}
    \caption{ {\tt Slug} $D_{\rm Norm}$ vs {\tt cigale} $\sqrt{\chi^2_{\rm red}}$ for the combined eYSCI and eYSCII populations in M51, M83, NGC~628 and NGC~4449, shown with different markers and colors. The black triangles display the position of the four examples of Fig.~\ref{fig:best_vs_match}. 
    The vertical dash-dotted line marks the threshold $D_{\rm Norm} = 4$ adopted in this work for the {\tt slug} fits, while the horizontal dash-dotted line marks the cut $\chi^2_{\rm red} = 50$ adopted by \citet{Pedrini26} and \citet{Lapeer26} for the {\tt cigale} fits of the same clusters. The arrows mark the region retained after the quality cuts. In {\tt cigale}, $\chi^2_{\rm red} = \chi^2 / (N-1)$, where $N$ is the number of filters in which a cluster is detected. The histograms show the distributions of the two quantities for all galaxies combined.}
    \label{fig:chi2vsnorm}
\end{figure}

In Fig.~\ref{fig:chi2vsnorm} we compare $D_{\rm Norm}$ with $\chi^2_{\rm red}$, from the {\tt cigale} fits of \citet{Pedrini25}, of the eYSC populations in the four galaxies. We use $\sqrt{\chi^2_{\rm red}}$ to
allow a closer comparison with $D_{\rm Norm}$, although the two quantities are not strictly equivalent and the comparison is therefore only qualitative. The two quantities show similar distributions.  
In the {\tt cigale} cluster analyses of \cite{Pedrini26} and \cite{Lapeer26}, after visual inspection of all the individual SEDs, they adopted a conservative choice of $\chi^2_{\rm red} < 50$ (dash-dotted horizontal line in Fig.~\ref{fig:chi2vsnorm}), aimed only at excluding major fit failures. Indeed, for bright sources with very small photometric uncertainties, even small systematic mismatches between models and data can produce large $\chi^2_{\rm red}$ or $D_{\rm Norm}$ values (see also Fig.~\ref{fig:best_vs_match}), even after adding a 5\% uncertainty in quadrature to account for zeropoints and calibration variations across the detectors. A high value of either of those parameters thus suggests, but does not necessarily imply, a bad fit. 

Here, we adopt $D_{\rm Norm} < 4$ (dash-dotted vertical line in Fig.~\ref{fig:chi2vsnorm}), retaining only clusters for which the {\tt slug} library contains a simulated cluster whose photometry deviates from the observed SED by less than $4\sigma$ on average.

This threshold is slightly higher than the typical values of $D_{\rm Norm}$ found in \cite{Krumholz15b}; however, we note that the number of photometric filters used in this work is larger than in that study. In Appendix~A, we show that the choice of cutoff does not drive the conclusions of this analysis, and that neither stricter nor looser choices affect the main results presented here.
\begin{figure}[htb!]
    \centering
    \includegraphics[width = 1.0\columnwidth]{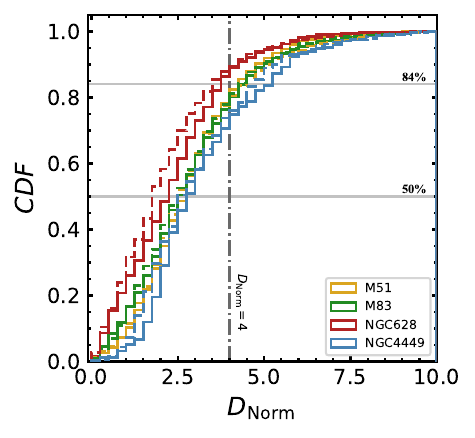}
    \caption{$CDF$ of the normalized photometric distance $D_{\rm Norm}$ of eYSCI (solid lines) and eYSCII (dashed lines) in M51, M83, NGC 628 and NGC 4449. Different colors correspond to different galaxies. A vertical dash-dotted line is drawn at $D_{\rm Norm} = 4$ representing the location of the quality cut applied in this analysis. Horizontal solid lines show the 50th and 84th percentiles of the $CDF$.}
    \label{fig:photdist}
\end{figure}

In Fig.~\ref{fig:photdist}, we show the cumulative distribution functions ($CDF$) of $D_{\rm Norm}$. The horizontal lines indicate the 50th and 84th percentiles of the cumulative distributions. In general, for $\sim$70-90\% of the clusters in each sample we obtain $D_{\rm Norm} < 4$, passing our adopted quality threshold. The final numbers of eYSCI (eYSCII) after applying this cut in $D_{\rm Norm}$ are 1314 (592), 815 (334), 674 (496) and 173 (180) for M51, M83, NGC~628 and NGC~4449, respectively.

%\caption{{\bf Observed photometry (black circles) of four randomly selected eYSCI clusters in M51, ordered by increasing $D_{\rm Norm}$ from top left to bottom right, compared with the photometry of the nearest {\tt slug} library model (golden diamonds) and of the best-fitting {\tt cigale} model from \citet{Pedrini25} (blue squares), between 0.2 and 2~$\mu$m. The cluster ID, $D_{\rm Norm}$ and $\chi^2_{\rm red}$ of each cluster are reported in the corresponding panel. Upper limits (S/N $<3$) are shown as empty black circles with downward arrows; they are included in the {\tt cigale} fit but excluded from the {\tt slug} analysis.}}

\subsection{SED fitting of oYSCs} 
\label{sec:slugFitoYSC}
The optically selected YSCs were also fitted with {\tt slug}, requiring the computation of different model libraries spanning the full age of the Universe ($\sim$~13 Gyr), and accounting for slightly different input assumptions. The construction of these libraries is described in the Appendix~B for the two adopted metallicities.

The subsample of oYSCs is selected to be bright in UV-optical HST observations and younger than 10 Myr; to be precise, we include clusters in the oYSC sample if the median age estimate returned by {\tt slug} is $\leq$ 10 Myr. For each cluster, the median age is determined as the value at which the cumulative distribution of the age posterior PDF reaches 50\%. The number of oYSCs after photometric distance and age cuts from the {\tt slug} fit is 211, 269, 473, 71 for M51, M83, NGC 628 and NGC 4449. We note that the number of oYSCs is significantly lower than that reported by \cite{Pedrini26}, where the catalogs were fitted with {\tt cigale}. This discrepancy may be due to the large uncertainties affecting age estimates around 10 Myr in {\tt slug} \citep{Krumholz15b}, and we present a detailed investigation and discussion in Sec.~\ref{sec:missing}. Tab.~\ref{tab:numbers} lists the final numbers of eYSCIs, eYSCIIs, and oYSCs recovered in this analysis, as well as the numbers obtained in \cite{Pedrini26} using {\tt cigale} after applying a $\chi^2_{\rm red} < 50$ cut.

\begin{deluxetable}{lccc}

\tablecaption{Number of eYSCIs, eYSCIIs, and oYSCs recovered in M51, M83, NGC~628, and NGC~4449 after applying the $D_{\rm Norm} < 4$ cut, as described in the text. For comparison, the numbers reported by \cite{Pedrini26} for the {\tt cigale} fit, using a different quality cut ($\chi^2_{\rm red} < 50$), are shown in brackets. The discrepancy between the numbers of oYSCs obtained by the two different methods is discussed in detail in Sec.~\ref{sec:missing}. }
\tablenum{2}
\label{tab:numbers}
\tablehead{\colhead{Galaxy} &  \colhead{eYSCI} &  \colhead{eYSCII} &  \colhead{oYSC}}
%% All data must appear between the \startdata and \enddata commands
\startdata
M51  & 1314 (1589) & 592 (768) & 211 (664)  \\ 
M83  & 815 (1001) & 334 (429) & 269 (1201) \\
NGC~628   & 674 (636) & 496 (512) & 473 (1495)  \\
NGC~4449   & 173 (211) & 180 (229) & 71 (162) \\
\enddata
\end{deluxetable}

\section{Results}
\label{sec:res}

\begin{figure*}[htb!]
    \centering
    \includegraphics[width = .85\textwidth]{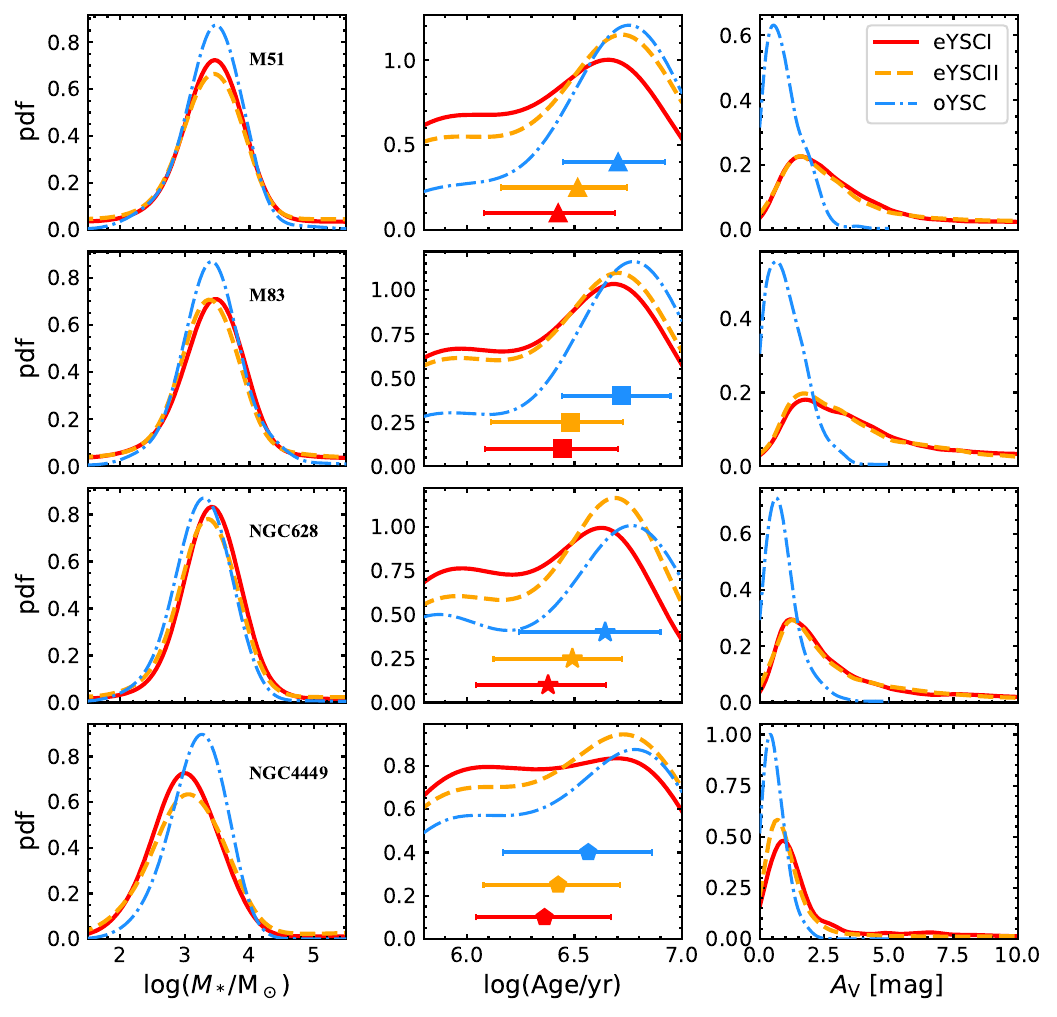}
    \caption{Normalized sum of individual marginalized posterior PDFs of log(mass), log(age) and $A_{\rm V}$ for the entire samples of clusters in the four galaxies. Each row shows a specific galaxy, whose name is displayed in the mass panel (left panel in each row). For each panel, different color and style of the curves correspond to the posterior PDFs of different cluster classes, where eYSCI are indicated with red solid curves, eYSCII with orange dashed curves, and oYSCs with blue dash-dotted curves. In each age panel (middle panel in each row), the markers represent the median values extracted from the cumulative of each combined posterior, where different colors represent different cluster classes. Error bars show the 25th-75th percentiles.}
    \label{fig:props_eysc}
\end{figure*}

For each observed eYSC, the results obtained from the {\tt slug} fit consist of marginalized posterior PDFs for stellar mass, age and extinction $A_{\rm V}$. 
To provide an overview of the posterior distributions for our samples of eYSCI and eYSCII in M51, M83, NGC 628 and NGC 4449, we present the sum of the marginalized posteriors of the respective entire sub-populations, in Fig.~\ref{fig:props_eysc}. While this visualization loses information on individual cluster PDFs, it provides a sense of how the recovered physical properties of each class of objects are distributed in the parameter space explored by the Bayesian fit, and informs us about the general properties of each sub-sample.

In the figure, each row corresponds to a specific galaxy. Different colors and line styles highlight different cluster classes, with eYSCI and eYSCII represented by red solid and orange dashed curves, respectively.
To provide a complete comparison of the cluster population younger than 10 Myr, we also include the sum of the posterior distributions of the oYSC populations, shown as blue dashed-dotted curves.

The mass distributions show that cluster masses range between 10$^2$ and 10$^5$ M$_{\odot}$, consistent with previous studies of eYSCs and oYSCs \citep{Chandar10,Adamo17,Messa18a,Knutas25}. For the three spiral galaxies M51, M83, and NGC~628, the median stellar masses are approximately 2400--2700 M$_{\odot}$ and no strong variations are observed between classes. In NGC 4449, eYSCs exhibit lower masses, with medians around 1000 M$_{\odot}$, as previously reported for this galaxy in \cite{Pedrini25}.

Focusing on the ages, several features within and across classes highlight important properties of these clusters. Across all four galaxies, the combined posterior distributions of both eYSCI and eYSCII reveal that these clusters span ages mostly between 1 and 6 Myr (log(Age/yr)$\sim 6.8$), with eYSCI (red curve) generally being younger than eYSCII (orange curve). The distributions additionally show that the fits preferentially return higher probabilities for two age ranges: one around 1--2 Myr and another between 4 and 6 Myr. This bimodality arises when combining the entire sample and is not a peculiar property of individual clusters. Individual cluster PDFs show mostly broad distributions peaked at either 1--2 Myr or 4--6 Myr. The accumulation of ages in these ranges may reflect limitations in the precision with which stellar models can constrain ages on $\sim$1--2 Myr timescales (see Sec.~\ref{sec:discussion}).
The oYSCs show a different distribution, with clusters generally older and extending up to 10 Myr and beyond.
For each age panel and cluster class, the symbols indicate the median values of the corresponding distributions, while the error bars represent the 25th-75th percentiles, confirming the trend visually inferred from the PDFs. We note that as each age combined distribution does not show a single peak, the median values rarely represent the peaks of the distributions.

Lastly, the $A_{\rm V}$ posterior distributions confirm that the distinction between eYSCI and eYSCII is not driven primarily by extinction. In all four galaxies, the posteriors follow broadly similar distributions. Small differences are seen in NGC 4449, where the eYSCII distribution is slightly shifted toward lower $A_{\rm V}$. The median values are $A_{\rm V} \approx 2.4$, 3.0 and 2.1 for M51, M83 and NGC 628, respectively, consistent with those found by \cite{Gregg26} using Balmer decrement. In NGC 4449, we find median values of about 1.2 and 0.9 for eYSCI and eYSCII, respectively, again in agreement with the authors' estimates.
As expected, the $A_{\rm V}$ distributions for oYSCs span lower values, as already noticed in \cite{Knutas25} in M83, with medians ranging from 0.5 in NGC4449 to about 0.9 in M51, confirming that these are more evolved and more exposed sources. We note that these posteriors are truncated at $A_{\rm V} = 5$ because of the different libraries used to fit these objects.

\section{Discussion} \label{sec:discussion}

The inferred eYSC properties presented in Sec.~\ref{sec:res} reinforce the picture emerging from the literature on the early phase of star cluster evolution and confirm the general trends found for their physical properties \citep{Sun24,Whitmore25,Rodriguez25,Ramambason26,Pedrini26,Linden26}. However, a number of differences arise when comparing results obtained with different fitting codes. Using the {\tt cigale} fitting code, \cite{Pedrini25} and \cite{Linden26} report the presence of a NIR excess between the model and observed SEDs, which they attribute to missing stellar evolutionary phases and dust components in the 1--5 $\mu$m wavelength range. Among the ingredients in {\tt slug} that could account for such effects are the stochastic sampling of the IMF and the inclusion of PMS stars in the resulting synthetic stellar models.

\subsection{Comparison with {\tt cigale}}
\label{sec:cigale}
%We discuss here the recovered properties from the {\tt cigale} and {\tt slug} fits.
In this section we compare the properties recovered with {\tt slug} to those obtained with the deterministic code {\tt cigale}. We focus on two cases. First, we run {\tt cigale} with a parameter grid matched as closely as possible to the {\tt slug} one ({\tt cigale4slug} in Tab.~\ref{tab:parameters}). This isolates the differences arising from the stochastic sampling in {\tt slug} and from the different stellar population models used by the two codes. Second, we compare the {\tt slug} results to the {\tt cigale} results published in \cite{Pedrini25} (see Tab.~\ref{tab:parameters}), which operates on a more extended nebular grid and includes dust emission models \citep{Draine14}, allowing us to fit the full FEAST photometric dataset up to the F444W filter. This configuration represents our fiducial {\tt cigale} setup, used in several papers of the FEAST collaboration \citep[e.g.,][]{Knutas25,Lapeer26,Pedrini26,Linden26}. 
For clarity, we focus our comparison on the population of eYSCI in M51, since this galaxy has the highest number of eYSCs in the sample, but similar trends are seen in the other galaxies and cluster classes (see Appendix~C).

As already described in Sec.~\ref{sec:res}, the results of the {\tt slug} fit consist of marginalized posterior PDFs of age, mass, and extinction for each observed cluster. Therefore, assigning single values for these parameters to enable a direct comparison with the best-fit values obtained with {\tt cigale} is not straightforward. The median and mode are both commonly used estimators of the most probable values of a posterior distribution, but both have limitations that must be taken into account. 
A fair comparison between the physical properties inferred by {\tt cigale} and {\tt slug} should account for the different methodologies adopted by the two codes. While {\tt slug} provides the marginalized
posterior PDF of each parameter, {\tt cigale} provides best-fit values together with
standard deviations (from the {\it bayes} output), which we use to construct normal
PDFs. For each physical parameter, we define a common grid of bins
and compute, for each cluster $k$, the probability $p^{\tt cigale}_{k,i}$ and
$p^{\tt slug}_{k,j}$ that the parameter falls in bin $i$ according to {\tt cigale} and
in bin $j$ according to {\tt slug}.
We then take the product of the two and sum over all clusters of the sample of eYSCI in M51:
\begin{equation}
\label{eq:prob}
  P_{ij} = \sum_{k=1}^{N} p^{\tt cigale}_{k,i}\, p^{\tt slug}_{k,j}
\end{equation}

\begin{figure*}[htb!]
    \centering
   
    \centering
    \begin{minipage}[t]{0.35\textwidth}
        \centering
        {\tt cigale4slug}\\[0.3em]
        \includegraphics[width=\linewidth]{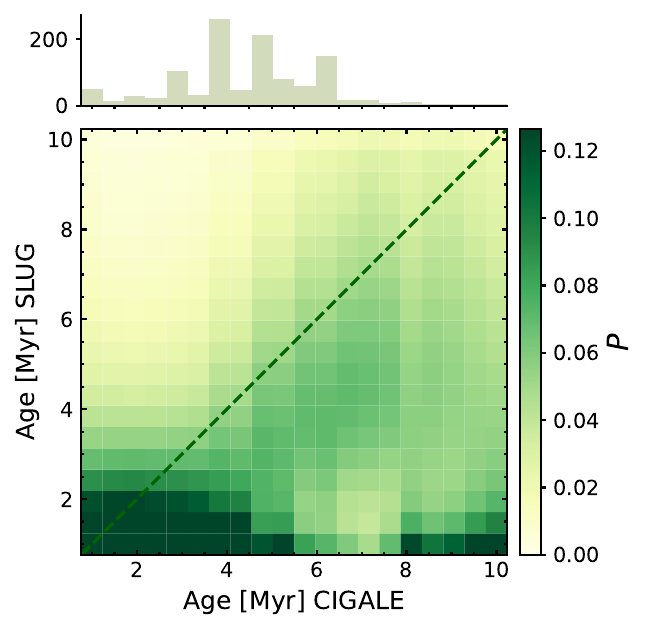}\\[0.4em]
        \includegraphics[width=\linewidth]{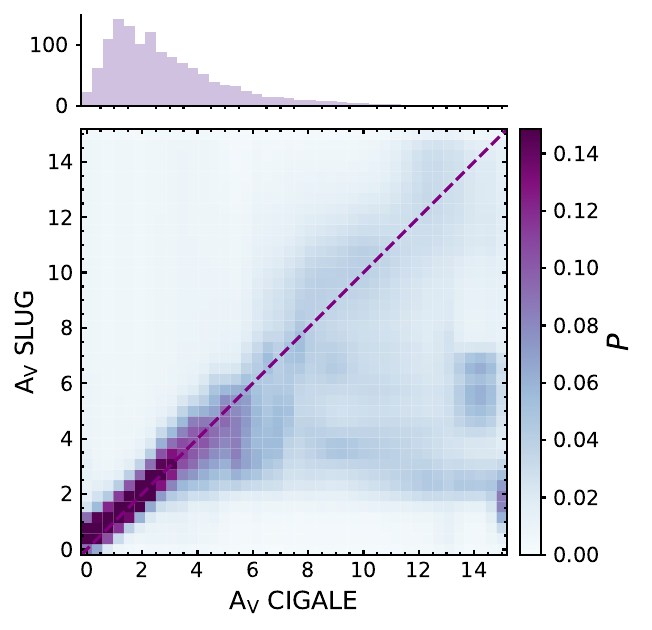}\\[0.4em]
        \includegraphics[width=\linewidth]{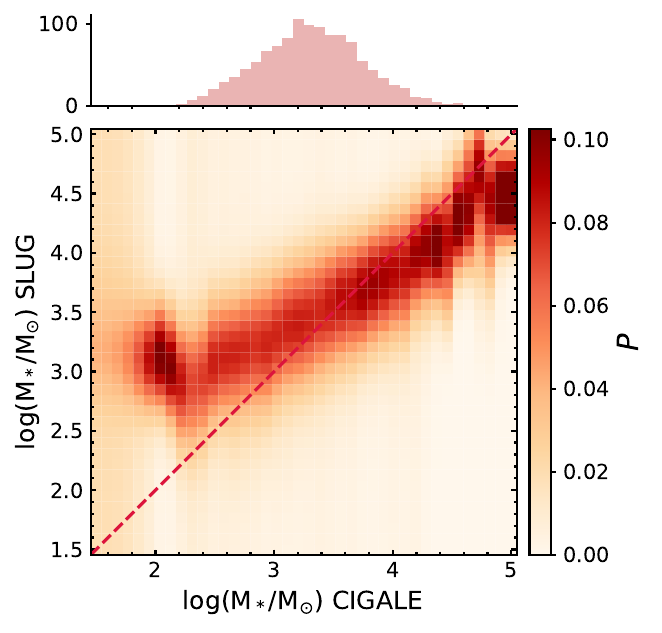}
    \end{minipage}
    \hspace{1.5em}
    \begin{minipage}[t]{0.35\textwidth}
        \centering
        {\tt cigale} in \citep{Pedrini25}\\[0.3em]
        \includegraphics[width=\linewidth]{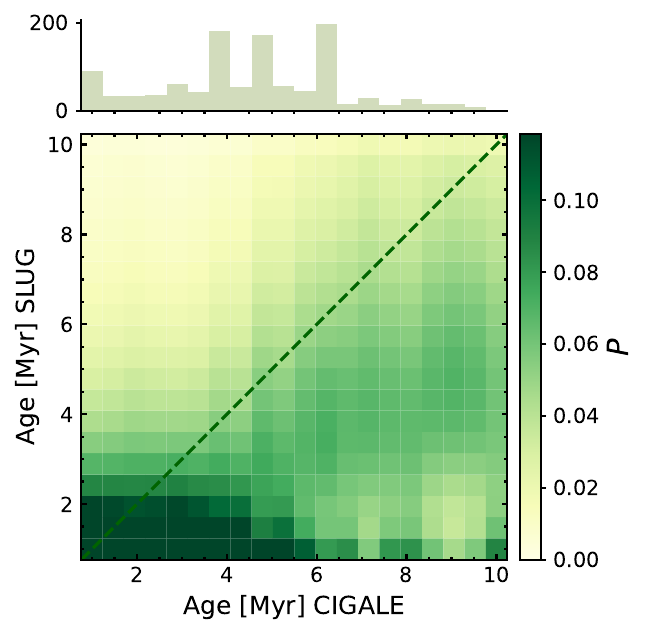}\\[0.4em]
        \includegraphics[width=\linewidth]{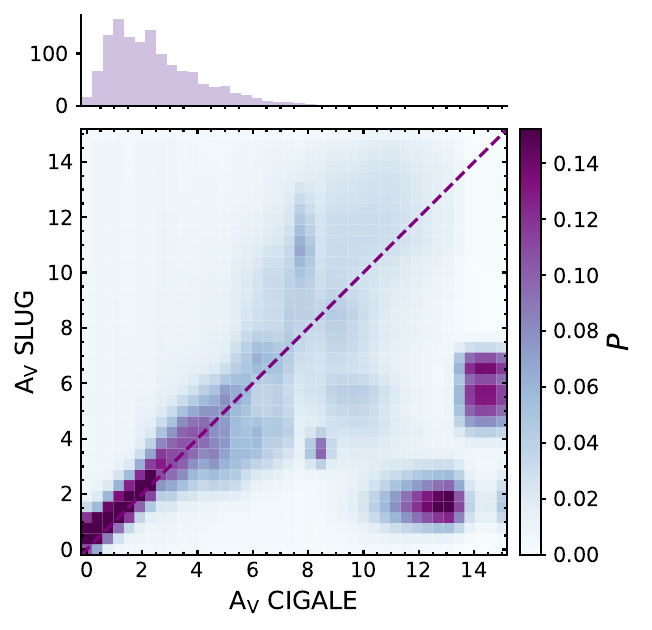}\\[0.4em]
        \includegraphics[width=\linewidth]{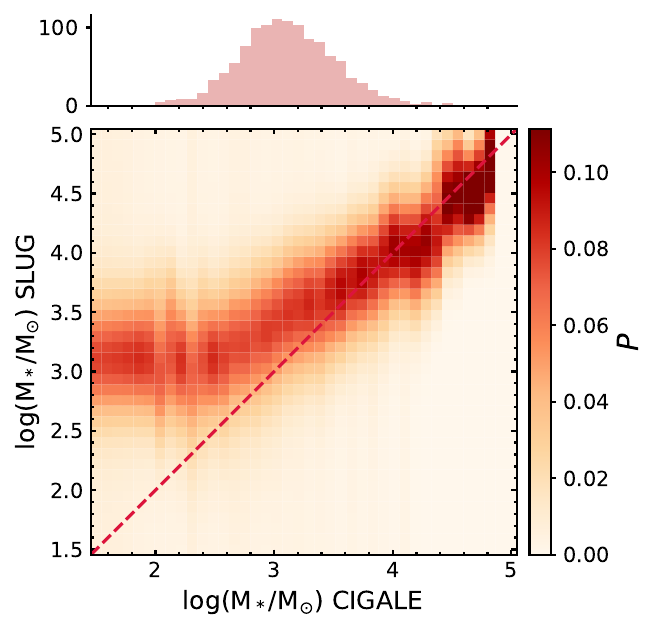}
    \end{minipage}
    \caption{
    Comparison between the physical properties inferred by {\tt slug} and {\tt cigale}, using the {\tt cigale4slug} matched grid (left panels) and the {\tt cigale} grid from \cite{Pedrini25} (right panels) , for the eYSCI sample in M51: age (top), extinction $A_{\rm V}$ (middle), and stellar mass
$M_*$ (bottom). Each panel shows the
combined PDF of the sample, $P_{ij}$ (Eq.~\ref{eq:prob}), with each column normalized to unity, as described in the text. Bins are 20 equally spaced bins in age centered between 1 and 10~Myr, 40 bins in $A_{\rm V}$ centered between 0 and 15~mag, and 40 bins in
$\log(M_*/{\rm M}_{\odot})$ centered between 1.5 and 5. For {\tt cigale}, $A_{\rm V} = R_{\rm V}\,E(B-V)_{\rm lines}/f_{\rm corr}$, with $R_{\rm V} = 3.1$.  The histogram above each panel shows the effective number of clusters in each {\tt cigale} bin. The dashed line indicates the
one-to-one relation.
}
    \label{fig:comp_sampling_likaSLUG}
\end{figure*}

In Fig.~\ref{fig:comp_sampling_likaSLUG}, we show the comparison between {\tt slug} and {\tt cigale} using the {\tt cigale4slug} matched grid (left panels) and the {\tt cigale} grid from \cite{Pedrini25} (right panels).
Each column of $P_{ij}$ is normalized to unity, so that it shows the
{\tt slug} distribution at fixed {\tt cigale} value, while the histograms on top show the
effective number of clusters in each {\tt cigale} bin.

%%%%%%%%%%%%%%%%%%%%%%%%%%%%%%%%%%

The top panels of Fig.~\ref{fig:comp_sampling_likaSLUG} show the age comparisons.
In both panels, a large fraction of the clusters fitted by {\tt cigale} with ages younger than 4 Myr are preferentially identified by {\tt slug} as being younger than 2 Myr. Clusters between 4 and 6 Myr in {\tt cigale} have a broader age distribution in {\tt slug}, with a large concentration still at 1-2 Myr in the latter analysis. For ages older than 6 Myr in {\tt cigale}, {\tt slug} preferentially outputs ages younger than 6 Myr, suggesting a possible bias introduced by {\tt cigale}. The possibility that {\tt cigale} may incorrectly assign older ages to some clusters has already been suggested in \cite{Pedrini25}. The latter used the Pa$\alpha$ equivalent width as evidence that these sources might instead correspond to younger clusters, a result that is supported here by the {\tt slug} analysis. Additionally, several clusters older than 7–8 Myr in {\tt cigale}, which {\tt slug} fits as 1–3 Myr sources, fall into a mass regime where stochastic sampling effects are non-negligible. In these mass regimes, the Pa$\alpha$ equivalent width-age relation can diverge substantially from deterministic models (see Fig.~11 in \citealt{Pedrini25}), allowing clusters with lower Pa$\alpha$ equivalent widths to still be identified as younger systems.

Generally, analyzing cluster ages within such a short timescale of 10 Myr is challenging and makes the results particularly susceptible to uncertainties. Inferring ages with an accuracy of $\sim$ 0.5--1 Myr naturally introduces significant scatter in the recovered distributions, making it difficult to identify specific trends. Moreover, at very young ages (1--3 Myr), the colors change only marginally, and the number of ionizing photons remains nearly constant \citep{Hawcroft25}. As a result, the emission-line properties are very similar across this age range.
A non negligible fraction of these uncertainties come from the challenges in modeling the evolution of massive stars \citep{Langer12,Smith14,Agrawal22,Eldridge22,Marchant24}. Additionally, the coupling between stellar feedback and the ISM makes this problem even more complex \citep{Thilker25,Viana26}. The apertures used here are small in order to to isolate star clusters, but those apertures are unlikely to include the full ionized gas emission, because the Strömgren sphere will always be more extended than the stellar distribution. This problem is not captured by any of the fitting parameters and is likely to be one of the largest limitations of any code attempting to include both stellar continuum and nebular emission on such small spatial scales.

%%%%%%%%%%%%%%%%%%%%%%%%%%%%%%%%%%%%%

In the middle panels of Fig.~\ref{fig:comp_sampling_likaSLUG} we present the comparison between the inferred extinctions. The $A_{\rm V}$ values recovered by {\tt slug} are consistent with the {\tt cigale} fits and follow the one-to-one relation up to $A_{\rm V} = 6$~mag. For $A_{\rm V} > 6$, the number of clusters is very low and the individual PDFs are broader. Therefore, the apparent deviations from the one-to-one relation in this regime are not significant. The few sources with higher {\tt cigale} $A_{\rm V}$ in the right panel likely reflect even broader {\tt cigale} PDFs resulting from the inclusion of dust emission in the \cite{Pedrini25} grid.
The marginalized posteriors for $A_{\rm V}$ refer to the stellar extinction and do not contain information about the nebular extinction $A_{\rm V, neb}$. Follow-up analysis within the FEAST program, based on NIRSpec spectroscopy of eYSCs in NGC 628 \citep{Faustino26}, will provide important constraints on $A_{\rm V, neb}$. A more robust estimate of this quantity will allow us to place stronger priors on the distribution of the multiplicative factor $f_{\rm corr}$ (see Sec.~\ref{sec:slugLib}) in {\tt slug}, potentially improving the uncertainties in the age estimates.

%%%%%%%%%%%%%%%%%%%%%%%%%%%%%%%%%%%%%

In the mass comparisons of Fig.~\ref{fig:comp_sampling_likaSLUG} (bottom panels), we note the impact of stochastic IMF sampling on the inferred stellar masses. For $M_* < 10^4$ M$_{\odot}$, the inclusion of stochasticity becomes important and cannot be neglected \citep{Cervino04,Calzetti10,Fouesneau10}. 
In this regime, clusters of a given stellar mass may host a variable number of massive stars and the massive end of the IMF is generally under-sampled. Deterministic models, which assume a fully sampled IMF, therefore predict a mass-to-light ratio that is too low for these clusters, resulting in underestimated masses. On the other hand, {\tt slug} recovers higher masses, since it accounts for the stochastic sampling of the IMF.

The masses are generally more consistent between the two codes for $M_* > 10^4$ M$_{\odot}$, where stochastic effects become less important. However, in the {\tt cigale4slug} grid (bottom left panel) {\tt cigale} finds slightly higher masses than {\tt slug}, as shown by the {\tt slug} distribution lying systematically below the one-to-one relation. We investigate this discrepancy in the next section, in the context of the different stellar models adopted in the fits.

We note that the comparison with the {\tt cigale} grid from \cite{Pedrini25} (right panels of Fig.~\ref{fig:comp_sampling_likaSLUG}) shows only small differences with respect to the results obtained with the matched grid (left panels of Fig.~\ref{fig:comp_sampling_likaSLUG}). This indicates that the inclusion of dust emission in the {\tt cigale} fits is not a dominant factor in the derived properties, and that the main differences between the two codes, driven by stochastic sampling of the IMF and by the adopted stellar models, persist regardless of the dust treatment, as already suggested in \cite{Pedrini25}. 

%%%%%%%%%%%%%%%%%%%%%%%%%%%%%%%%%%%%%

\subsubsection{The role of stellar models and pre-main-sequence stars}
\label{sec:pms}
The mass differences between {\tt slug} and {\tt cigale} noted using the matched grid in the bottom left panel of Fig.~\ref{fig:comp_sampling_likaSLUG}, with {\tt cigale} finding slightly higher masses than {\tt slug}, in the mass regime where stochastic effects are less important, likely arise from the different stellar models adopted by the two codes. While {\tt cigale} uses the \citet{Bruzual03} single stellar populations, based on the Padova evolutionary tracks \citep[e.g.,][]{Bressan93,Fagotto94}, in {\tt slug} we adopt the MIST models \citep{Choi16,Dotter16}, which include the emission from PMS stars and a more recent mass-loss prescription calibrated against observations of, for instance, Wolf-Rayet stars, O stars, and blue and red supergiants.

\begin{figure*}[htb!]
    \centering
    \includegraphics[width=.99\textwidth]{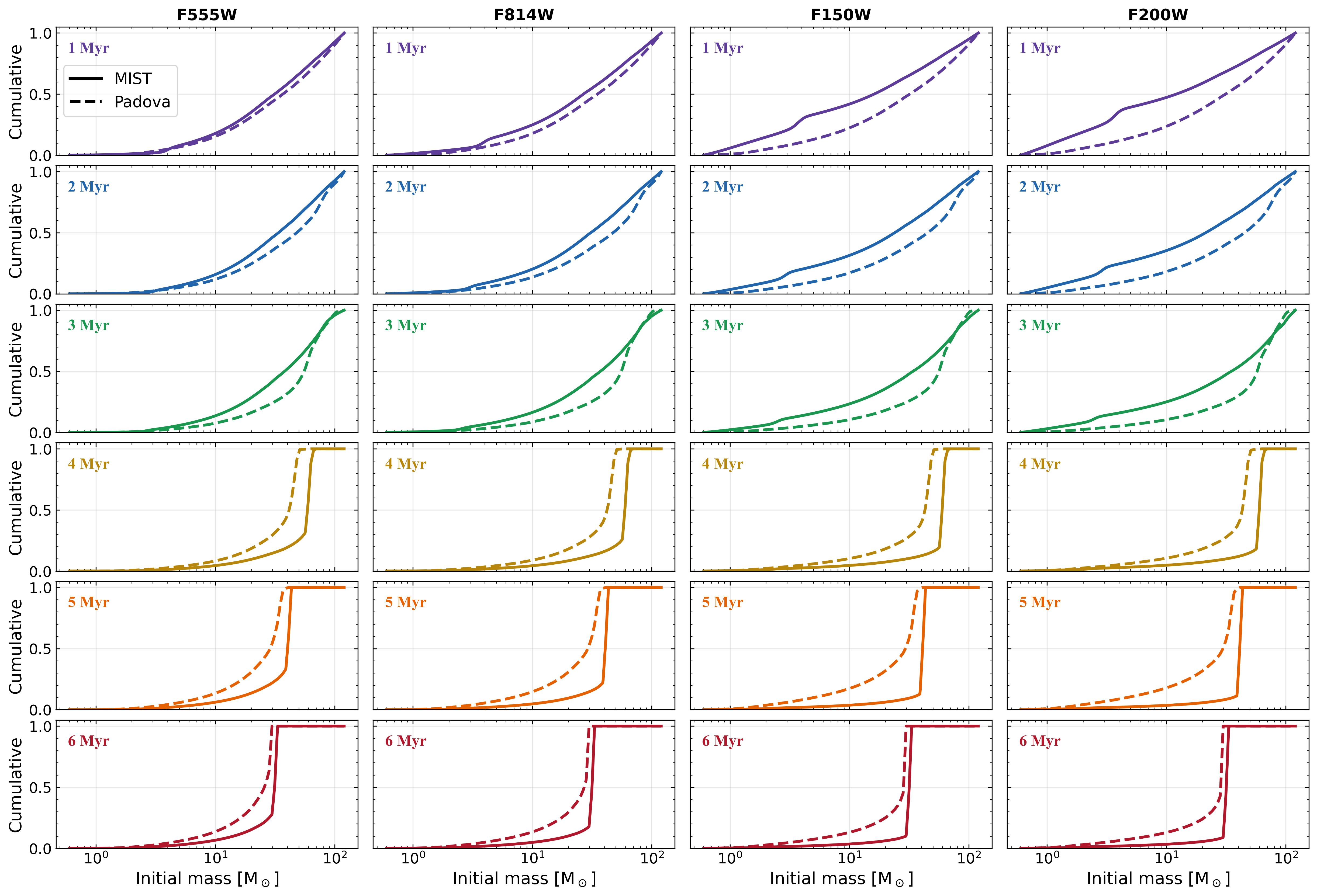}
    
    \caption{
    Cumulative luminosity, normalized to the total, as a function of initial stellar mass in the HST F555W and F814W and JWST F150W and F200W filters (columns), for ages from 1 to 6~Myr (rows). The curves are computed from the Padova (dashed lines) and MIST (solid lines) isochrones, weighting the luminosity of each star by a \citet{Chabrier03} IMF to represent a fully sampled stellar population. With increasing age, the curves reach unity at progressively lower masses, as the most massive stars have ended their evolution; the steep rise just below this limit reflects the large contribution of the most massive surviving stars in evolved phases.
}
    \label{fig:mistVSpadova}
\end{figure*}

To investigate the impact of the two different stellar models in our estimates, in Fig.~\ref{fig:mistVSpadova} we show the cumulative luminosity in the HST and JWST F555W, F814W, F150W and F200W filters as a function of stellar initial mass, computed from the Padova and MIST isochrones for ages between 1 and 6~Myr. The luminosity of stars of each initial mass is weighted by a \citet{Chabrier03} IMF, so that the curves show the contribution of stars of different masses to the total flux of a fully sampled stellar population. At ages of 4, 5, and 6~Myr, the different prescriptions for the evolution of massive stars in the two models produce significant differences in the integrated optical and NIR flux: in the MIST isochrones, the most massive stars contribute substantially more optical and NIR light than in the Padova isochrones. As a result, {\tt slug} requires less mass to reproduce the observed flux. This could explain the lower masses obtained with {\tt slug} for clusters with $M_* \sim 10^4$--$10^5\,{\rm M}_{\odot}$. Future work will explore this further using more recent stellar models in {\tt cigale} \citep{Stoyanova26}. 

On the other hand, at the youngest ages (1--2~Myr), stars with masses up to $\sim 6\,{\rm M}_{\odot}$ are still in the PMS phase in the MIST models \citep{Dotter16}, while PMS evolution is not included in \cite{Bruzual03}. In MIST, these stars contribute 30--50\% of the total flux in the F150W and F200W filters, as shown by the bump in the cumulative distributions at masses $\lesssim 10$ M$_{\odot}$. Including the PMS emission in {\tt slug} therefore adds a significant contribution in the NIR, which may help explain the NIR excess observed at these ages by \citet{Pedrini25}. Moreover, the lack of PMS emission may also contribute to explaining the older ages obtained with {\tt cigale} (top panels of Fig.~\ref{fig:comp_sampling_likaSLUG}): to reproduce the observed NIR flux of the youngest clusters, the code favors older ages, whose SEDs are redder in the NIR. Since the $A_{\rm V}$ values recovered by the two codes are in good agreement, this missing component appears to be compensated mainly through the age rather than the extinction.

In the mass comparison using the {\tt cigale} grid from \cite{Pedrini25} (bottom right panel of Fig.~\ref{fig:comp_sampling_likaSLUG}), the two codes return similar masses for $M_* > 10^4$ M$_{\odot}$, in contrast to what was found in the matched comparison. However, this agreement is likely not due to a better description of the stellar populations, but rather to the additional NIR flux from the dust emission models, which lowers the NIR mass-to-light ratio of the {\tt cigale} models and partly compensates for the higher contribution of the massive stars in the MIST isochrones.

\subsection{Consistency of oYSC ages in the {\tt slug} fit }\label{sec:missing}

In Sec.~\ref{sec:slugFitoYSC}, we described the differences in the number of oYSCs recovered by the {\tt cigale} and {\tt slug} analyses. Among the optically selected clusters for which {\tt cigale} indicates an age younger than 10 Myr, only about a third are found to be that young when analyzed with {\tt slug}. 

\begin{figure*}[htb]
    \centering
    \includegraphics[width = 0.46\textwidth]{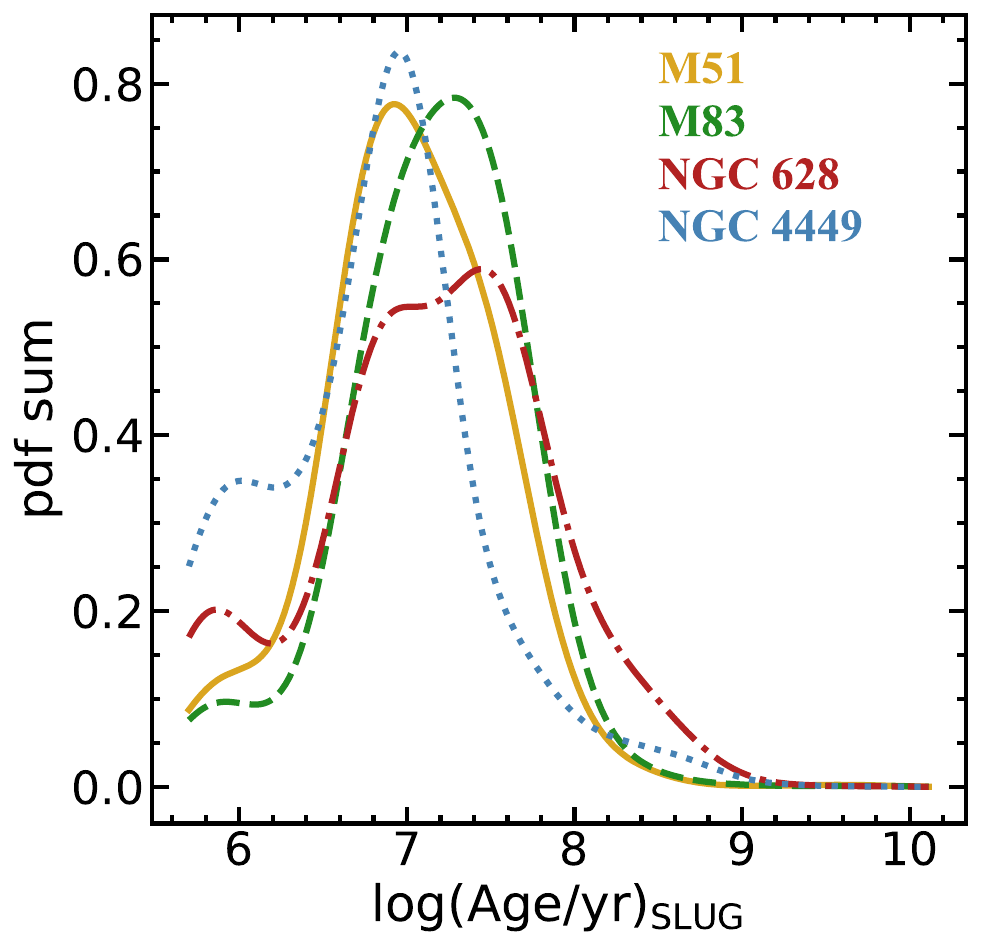}
    \hfill
    \includegraphics[width = 0.52\textwidth]{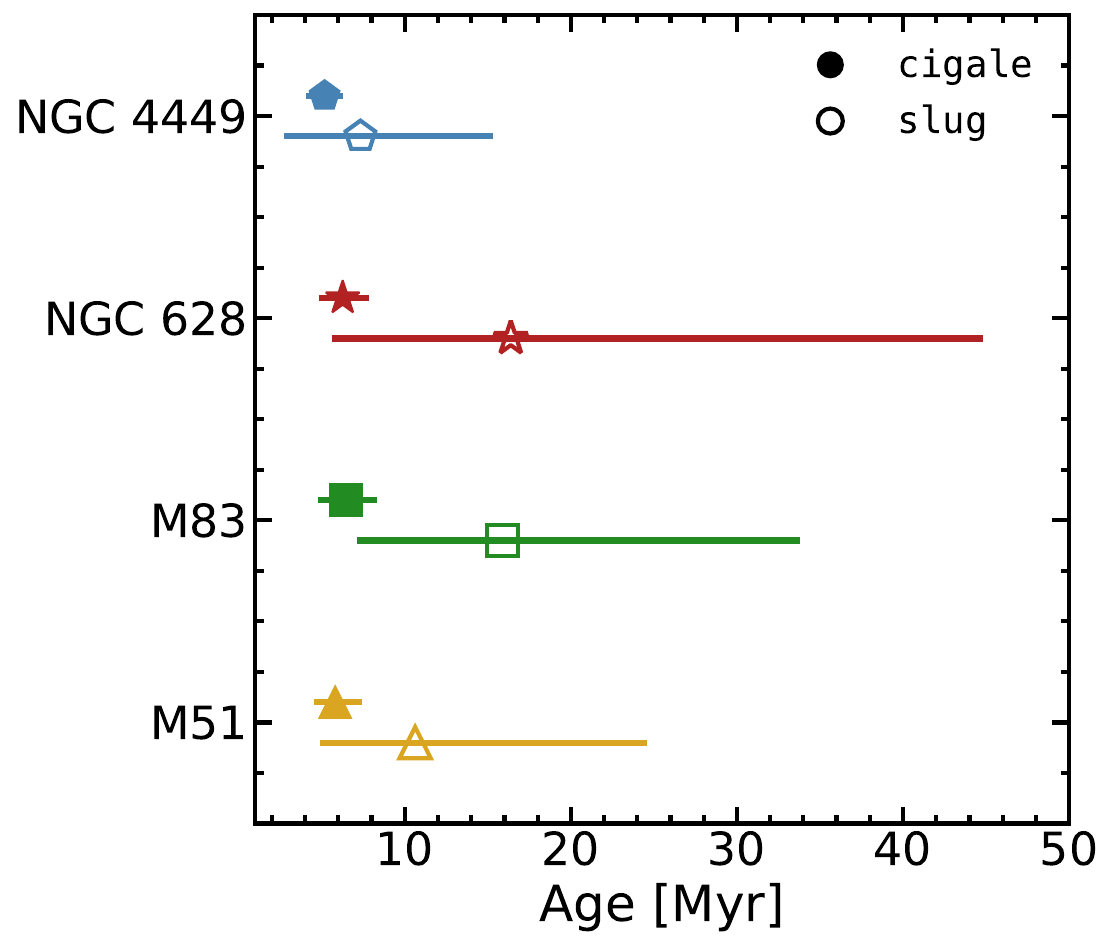}
    \caption{Age posterior PDFs of oYSCs. {\it Left}: normalized sum of the individual marginalized {\tt slug} age PDFs for the four galaxies, for the oYSC population selected using the {\tt cigale} selection criteria described in the text. Different colors and line styles indicate the different galaxies. {\it Right}: 25th, 50th, and 75th percentiles of the combined age PDFs from {\tt slug} (open markers) and {\tt cigale} (filled markers). The markers show the 50th percentiles and the error bars the 25th--75th percentile range. The {\tt cigale} combined PDFs are computed by summing, for each cluster, a normal PDF centered on the best-fit age with width given by the corresponding uncertainty. Different markers correspond to different galaxies, with colors matching those in the left panel.}
    \label{fig:missingopt}
\end{figure*}

Age estimates around 10 Myr are affected by several degeneracies, making it challenging to determine cluster ages with high confidence  at this stage.
To further investigate this issue, we analyzed the age posterior distributions inferred by {\tt slug} for the optical clusters analyzed with {\tt cigale} and selected to be younger than 10 Myr (see Tab.~\ref{tab:numbers}). In the left panel of Fig.~\ref{fig:missingopt}, we show the normalized sum of the individual marginalized age posterior PDFs for this sample. In M51 and NGC 4449, the combined PDFs peak around 10 Myr, while in M83 the peak is located at approximately 20 Myr and in NGC 628 we observe a broader distribution. The broadness of these PDFs and the range of ages recovered suggest that {\tt slug} is generally inferring ages consistent with those by {\tt cigale}, rather than producing completely different age distributions.

More specifically, in the right panel of Fig.~\ref{fig:missingopt} we show the 25th, 50th, and 75th percentiles of the combined PDFs shown in the left panel. To compare these results with the {\tt cigale} fits, for each cluster we generate a normal PDF centered on the best-fit age and with a width given by the {\tt bayes\_err} uncertainty. We then compute the normalized combined PDF for the full oYSC sample. For each galaxy, the 50th percentiles of the {\tt cigale} and {\tt slug} cumulative distributions are shown by filled and empty markers, respectively, while the error bars indicate the 25th--75th percentile range. We find that, for M51 and NGC 4449, {\tt slug} generally recovers ages that are consistent with those derived by {\tt cigale}. In NGC 628 and M83, the two methods are consistent within $\approx$ 1 and 2$\sigma$, respectively. The two codes treat uncertainties differently: the broader confidence intervals returned by {\tt slug} reflect the additional uncertainty introduced by stochastic sampling and model degeneracies, whereas the uncertainties reported by {\tt cigale} are driven primarily by photometric errors.

\begin{figure}[htb]
    \centering
    \includegraphics[width = \columnwidth]{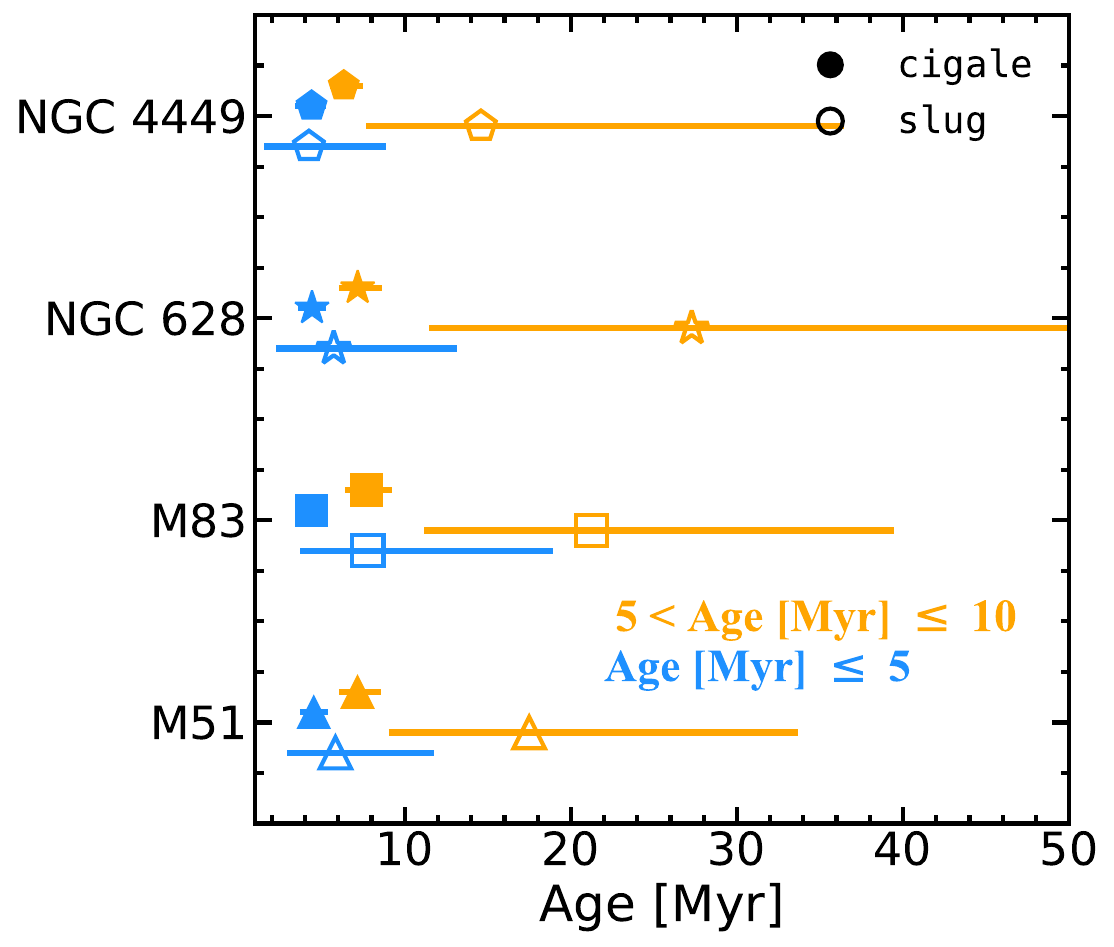}
    \caption{Same as the right panel of Fig.~\ref{fig:missingopt}, for oYSCs split into two age bins at 5~Myr, based on their {\tt cigale} ages. Colors indicate the age bin. Open and filled markers show the {\tt slug} and {\tt cigale} combined PDFs, respectively.}
    \label{fig:missingopt_split}
\end{figure}

To further assess the consistency of the oYSC ages recovered by {\tt cigale} and {\tt slug}, Fig.~\ref{fig:missingopt_split} presents the same analysis shown in Fig.~\ref{fig:missingopt}, but dividing the sample of oYSCs selected to be younger than 10 Myr with {\tt cigale} in two sub-samples with ages above and below 5 Myr. The distributions reveal that the two methods are consistent for ages younger than 5 Myr, meaning that both codes recover similar ages for this population. For clusters assigned ages between 5 and 10 Myr by {\tt cigale}, however, the scatter between the two methods increases. This increased scatter is consistent with the well known degeneracies introduced by the onset of the red supergiant phase \citep{Maiz09,Adamo17,Hannon19}, which make precise age determinations from optical clusters more challenging for deterministic approaches. For eYSCs instead, the age determination is dominated by the presence of compact ionized gas emission and red supergiants play a minor role. By explicitly accounting for stochastic IMF sampling, {\tt slug} predicts broader posterior distributions during this stage of cluster evolution, providing a more realistic representation of the age uncertainties due to the complex red supergiant color evolution \citep{Fouesneau12}. In particular, stochastic variations in the number and properties of red supergiants can produce significant fluctuations in the integrated colors, allowing the observed colors to be reproduced at slightly older ages than predicted by models assuming a fully sampled IMF. Consequently, strict age thresholds (e.g., 10~Myr) should be applied with caution to the
results of stochastic models, as the broad age posteriors at these ages imply that the full PDF, rather than a single value estimate (e.g., the median or mode), must be considered when classifying oYSCs.

\begin{figure}[htb]
    \centering
    \includegraphics[width = \columnwidth]{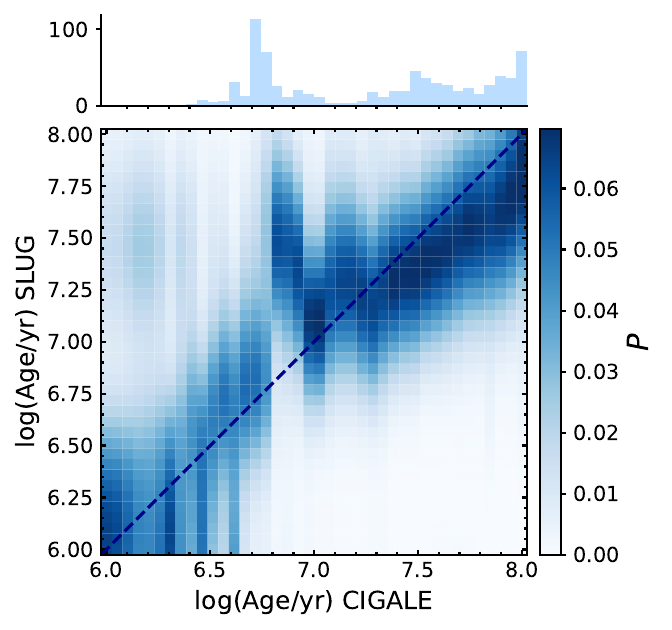}
    \caption{Same as the top right panel of Fig.~\ref{fig:comp_sampling_likaSLUG}, but for the optically selected clusters in M51, over the age range 1--100~Myr. The {\tt slug} library for optical clusters is shown in Tab.~B1, while for {\tt cigale} we used the grid in \cite{Pedrini25} adapted for optical clusters. }
    \label{fig:heatmap_OPT}
\end{figure}

More generally, a comprehensive analysis of the age distribution of optically selected clusters requires careful treatment of the various sources of uncertainty, due to the larger number of degeneracies that arise when considering the full age range from $\sim$1 Myr to $\sim$13 Gyr. \citet{Krumholz15b} presented an in-depth {\tt slug} analysis of the optically selected cluster population in NGC~628 from the LEGUS survey \citep{Calzetti15, Adamo17}, demonstrating the challenges of deriving cluster ages while accounting for stochastic IMF sampling.
Recently, different approaches have been explored to improve age estimates for optically selected clusters in the 1--10 Myr regime. For example, \citet{Whitmore25} combined detailed visual classifications with empirical HST--JWST SED templates, with the aim of isolating clusters with the presence of feedback signatures such as ionized gas emission and PAHs. Beyond ages of $\sim7$ Myr, the onset of the red supergiant phase introduces degeneracies in the optical colors, making age determinations increasingly uncertain and producing the well known gap in the age distribution recovered by deterministic SED fitting codes \citep{Fouesneau10,Whitmore11,Adamo17}. Fig.~\ref{fig:heatmap_OPT} compares the ages inferred by {\tt slug} and {\tt cigale} for optically selected clusters between 1 and 100 Myr. The two methods are in good agreement below $\sim5$--6 Myr (see also Fig.~\ref{fig:missingopt_split}), with some scatter at ages below 3~Myr due to low-number statistics, and again above $\sim30$--50 Myr. In contrast, the intermediate age range is characterized by substantially larger scatter. As mentioned above, this behavior is consistent with the impact of the red supergiant loop and highlights the key importance of incorporating stochastic IMF sampling when constraining cluster ages during this evolutionary phase.

\subsection{Age evolution across cluster classes}

In Sec.~\ref{sec:res} we showed that the age distributions exhibit variations between eYSCI, eYSCII and oYSCs. While the eYSCI are selected based on prominent compact emission in Pa$\alpha$ and 3.3~$\mu$m PAH, the eYSCII show more diffuse PAH emission, suggesting that these clusters represent a subsequent evolutionary phase in the cluster emergence process. To further assess this, the symbols in the age panels of Fig.~\ref{fig:props_eysc} allow us to better compare median values of the combined posterior age distributions.

Focusing on the eYSCI and eYSCII, we find that, for all the four galaxies, eYSCII are generally older than eYSCI. The uncertainties still play a dominant role and the scatter is large, as shown by the 25th-75th percentiles bars associated with each median point. However, the distributions point toward older ages for the eYSCII. In the lower-metallicity dwarf NGC~4449, we find a higher fraction of eYSCI with ages of 1--3~Myr than in the other galaxies, possibly reflecting the shorter PDR emergence timescale observed in this galaxy \citep[see Fig.~4 of][]{Pedrini26}. However, a larger sample of dwarf galaxies, such as that provided by FLEET (JWST GO 9734), is needed to investigate this trend further.

Averaging over the four galaxies, we find that the 25th, 50th, 75th percentiles of the eYSCI distributions are about 1, 2 and 4.5 Myr respectively, against the 1, 3 and 5.5 Myr found for the eYSCII population, suggesting differences between them.
Although previous works have analyzed the eYSCI and eYSCII classification as an evolutionary sequence, here  we recover for the first time a quantitative age difference between the two populations without any prior knowledge in {\tt slug} about PAH and dust emission. The fact that {\tt slug} recovers this age trend confirms that the properties of the eYSCs are driven by the star cluster population responsible for ionizing the gas and enhancing PAH emission. 
It is worth noting, however, that the accumulation of solutions at 1--2~Myr and 4--6~Myr suggests limitations in the current modeling that will require further investigation.

Finally, the median ages of the oYSCs confirm that these objects represent a subsequent and final phase of the emergence process, as shown by the general older ages found for this sample. Averaged over the four galaxies, the median oYSC age is about 5 Myr, with 25th–75th percentiles of 1–8 Myr. However, given the considerations discussed in the previous section, we expect to retrieve a higher number of oYSCs with older ages, when accounting for the uncertainties in the selection of optical clusters younger than 10 Myr. An analysis of the total emergence timescales as a function of cluster physical properties using {\tt slug}, similarly to that presented in \cite{Pedrini26}, will need to account for the uncertainties described above and the complexity of the posterior PDFs we obtain.

\section{Conclusion} \label{sec:conc}

In this paper, we explored the capabilities of the {\tt slug} SED fitting code in inferring the physical properties of thousands of eYSCs and YSCs in four galaxies from the FEAST program. We presented an in-depth overview of the results obtained in this analysis and we discussed their implications, focusing in particular on the comparison with previous results from the {\tt cigale} code \citep{Pedrini25}. Our main conclusions are the
following:

\begin{itemize}
    \item The marginalized posterior distributions for mass, age and extinction found by {\tt slug} are in agreement with literature results for the same and similar samples. The median values from the age posteriors of eYSCI and eYSCII average $\sim$2 and $\sim$3 Myr, respectively, confirming the evolutionary sequence eYSCI $\rightarrow$ eYSCII, even though {\tt slug} does not include PAH and dust emission. These results confirm with SED fitting that the evolutionary sequence eYSCI $\rightarrow$ eYSCII $\rightarrow$ oYSC is driven by the star clusters evolution during the first 10 Myr.

    \item In the mass regime dominated by stochastic IMF sampling ($M_* \lesssim 10^4$M$_{\odot}$), {\tt slug} yields systematically higher masses than {\tt cigale}, as expected from its stochastic treatment of the stellar populations.

    \item At higher masses ($M_* \sim 10^4$--$10^5$ M$_{\odot}$), where stochastic effects are less important, {\tt cigale} returns slightly higher masses than {\tt slug}. We attribute this offset to the different stellar models adopted by the two codes, which adopt different prescriptions for the evolution of massive stars.

    \item {\tt Slug} generally recovers younger ages than {\tt cigale}, although model uncertainties still play an important role in the age estimation of individual clusters. In the 7-10~Myr range recovered by {\tt cigale}, eYSCI, traced by their compact ionized gas emission, show younger ages in the {\tt slug} fit, confirming expectations that these sources are indeed younger and cannot produce that amount of ionizing photons at such older ages. PMS stars, included in the MIST models but not in {\tt cigale}, contribute up to 30--50\% of the NIR flux at the youngest ages (1--2~Myr). This component may explain part of the NIR excess reported by \citet{Pedrini25}, as well as the older ages obtained with {\tt cigale}, which compensates for the missing NIR flux with redder, older models. 
    
    \item The $A_{\rm V}$ comparison suggests that both codes retrieve consistent extinction distributions, with the majority of the points following the one-to-one relation.

    \item While {\tt slug} and {\tt cigale} yield consistent age distributions for the optically detected clusters, fewer than 1/3 of the clusters with {\tt cigale} ages $<10$~Myr are also younger than 10~Myr in {\tt slug} when point estimates (median or mode) are used. This disagreement arises for clusters with {\tt cigale} ages of 6--10 Myr and not from the ones that {\tt cigale} fits with ages $\leq$ 5 Myr. In the 6--10~Myr regime, {\tt slug} infers slightly older ages with broader PDFs, possibly due to the stochastic variations in the red supergiant phase. We conclude that cluster selections based on strict age thresholds should rely on the full posterior distributions rather than on single-value estimates.
    
\end{itemize}

Incorporating dust emission from the NIR and MIR represents an important next step for further improving the constraints on these populations. In our sample of eYSCs, the NIR/MIR colors show prominent emission from PAHs and warm dust surrounding these objects \citep{Linden26,Pedrini26}. Including dust models within the {\tt slug} framework will allow us to extend the observational wavelength coverage provided by FEAST while increasing the robustness of the inferred physical properties.

\section*{acknowledgments}
This work is based in part on observations made with the NASA/ESA/CSA James Webb Space Telescope, which is operated by the Association of Universities for Research in Astronomy, Inc., under NASA contract NAS 5-03127. The data were obtained from the Mikulski Archive for Space Telescopes (MAST) at the Space Telescope Science Institute. These observations are associated with program \# 1783. Support for program \# 1783 was provided by NASA through a grant from the Space Telescope Science Institute, which is operated by the Association of Universities for Research in Astronomy, Inc., under NASA contract NAS 5-03127. The specific observations analyzed can be accessed via\dataset[10.17909/f4vm-c771]{http://dx.doi.org/10.17909/f4vm-c771}. All our data products are available at MAST as a High Level Science Product via \dataset[10.17909/6dc1-9h53]{https://doi.org/10.17909/6dc1-9h53} and on the FEAST webpage https://feast-survey.github.io/.
A.A and A.P. acknowledge support from the Swedish National Space Agency (SNSA) through the grant 2021- 00108. A.P. acknowledges support from foundations managed by The Royal Swedish Academy of Sciences.
A.A. and H.F.V. acknowledge support from SNSA 2023-00260.
KG is supported by the Australian Research Council through the Discovery Early Career Researcher Award (DECRA) Fellowship (project number DE220100766) funded by the Australian Government. 
KG is supported by the Australian Research Council Centre of Excellence for All Sky Astrophysics in 3 Dimensions (ASTRO~3D), through project number CE170100013. ADC acknowledge the support from the Royal Society University Research Fellowship URF/R1/191609 (PI: ADC). MM acknowledges financial support through grants PRIN-MIUR 2020SKSTHZ, the INAF GO Grant 2022 “The revolution is around the corner: JWST will probe globular cluster precursors and Population III stellar clusters at cosmic dawn,” and by the European Union – NextGenerationEU within PRIN 2022 project n.20229YBSAN - "Globular clusters in cosmological simulations and lensed fields: from their birth to the present epoch”. M.R.K. acknowledges support from the Australian Research Council through Laureate Fellowship FL220100020. E.P.A. acknowledges support from NASA ATP grant 80NSSC24K0935.

\section*{Appendix}

\section*{A. Sensitivity to the choice of $D_{\rm Norm}$ cutoff}
\begin{figure*}[htb!]
    \centering
    \includegraphics[width = .85\textwidth]{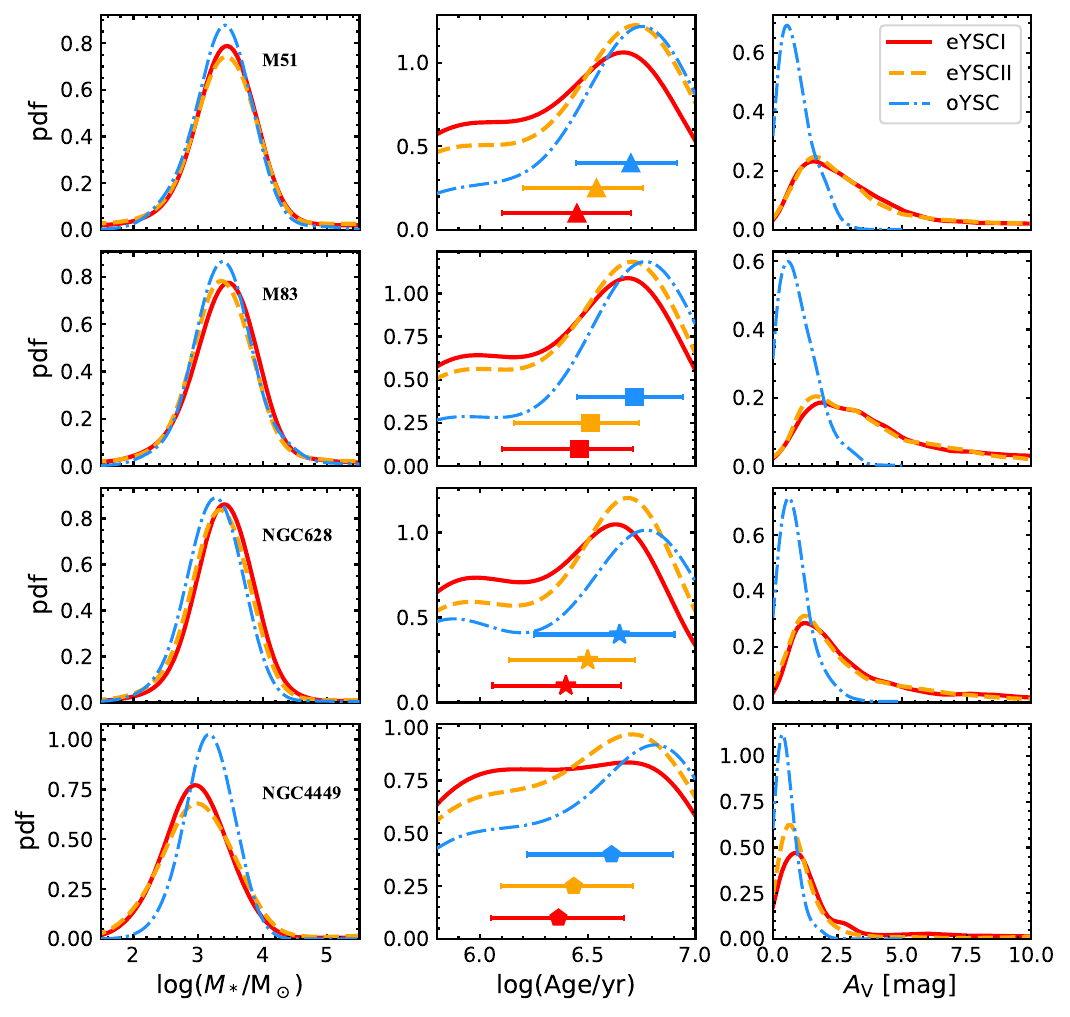}
    \caption{Same as Fig.~\ref{fig:props_eysc}, but for $D_{\rm Norm} < 3$.}
    \label{fig:props_eysc_Dnorm3}
\end{figure*}

\begin{figure*}[htb!]
    \centering
    \includegraphics[width = .85\textwidth]{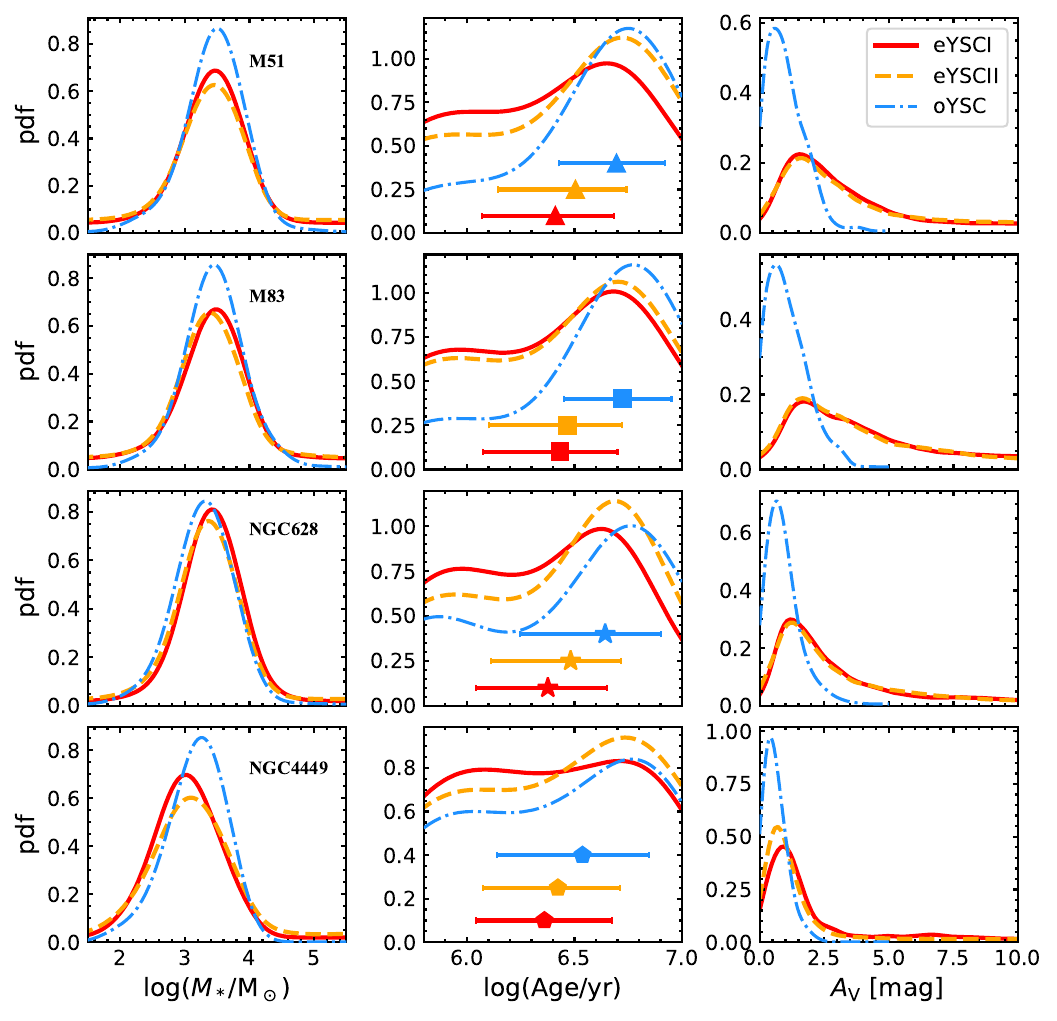}
    \caption{Same as Fig.~\ref{fig:props_eysc}, but for $D_{\rm Norm} < 5$.}
    \label{fig:props_eysc_Dnorm5}
\end{figure*}

In Sec.~\ref{sec:slugFit}, we introduce our choice to limit our sample to clusters with photometric distance $D_{\rm Norm} < 4$. Here, we investigate whether this choice affects the main results of the analysis presented in Fig.~\ref{fig:props_eysc}. In Fig.~\ref{fig:props_eysc_Dnorm3} and Fig.~\ref{fig:props_eysc_Dnorm5}, we present the same combined posterior PDFs shown in Fig.~\ref{fig:props_eysc}, this time applying different cutoffs of $D_{\rm Norm} < 3$ and $D_{\rm Norm} < 5$, respectively. For all four galaxies, the lower cutoff still returns more than 50\% of the objects in the sample (see Fig.~\ref{fig:photdist}). We find that, in both cases, our main results and conclusions are insensitive to the choice of a stricter or more permissive cutoff in $D_{\rm Norm}$. 

\section*{B. Optical libraries}

As described above, the HST optically selected clusters were fitted using a different library, since these clusters can be as old as the age of the Universe and are generally less extincted than eYSCs. Specifically, the optical library samples cluster ages between 0.5 Myr and 13 Gyr from a flat PDF in log(age), such that each dex contains approximately the same number of clusters, following the approach adopted by \cite{Krumholz15b}. We also restrict the reddening to $0 \leq A_{\rm V} \leq 5$, as these clusters are generally less embedded and more exposed than eYSCs \citep[e.g.,][]{Knutas25}. All other library parameters are unchanged from those adopted for the eYSCs library. A summary of the parameters adopted for the optical libraries is found in Tab.~B1. Additionally, Tab.~B2 lists the HST filters used for the photometric analysis of both the eYSC and optically selected cluster samples in each galaxy.

\begin{deluxetable*}{ll}
\label{tab:opt}
\tabletypesize{\scriptsize}
\tablecaption{Parameters for {\tt slug} optical libraries}
\tablenum{B1}
\tablehead{\colhead{} &  \colhead{{\tt slug} optical}}

\startdata
{\bf Filters} & HST and F115W, F150W, F187N, F200W \\
{\bf Stellar Population}  & MIST, \texttt{starburst99} stellar atmospheres \\
{\bf Age} & 0.5 Myr to 13 Gyr (drawn from uniform PDF in log(Age)) \\
{\bf IMF}  & \cite{Chabrier03} \\
{\bf metallicity} & Z$_{\odot}$ (0.4~Z$_{\odot}$ for NGC~4449) \\
{\bf logU}  & -2.5 \\
{\bf $n_{\rm e}$}  & 100 cm$^{-3}$ \\
{\bf $f_{\rm esc}$} & 0.27 \\
{\bf $A_{\rm V}$} & 0 to 5 mag (drawn from uniform PDF)\\
{\bf $f_{\rm corr}$}  & 1 to 2.5 (drawn from uniform PDF)\\
{\bf Extinction law} & Milky Way \citep{Fitzpatrick99}\\
{\bf $R_{\rm V}$}  & 3.1\\
\enddata

\end{deluxetable*} 

\begin{deluxetable*}{lc}
\tablecaption{HST filters used in this paper}
\tablenum{B2}
\tablehead{\colhead{Galaxy} &  \colhead{HST} }
%% All data must appear between the \startdata and \enddata commands
\startdata
M51  & WFC3/F275W, WFC3/F336W, ACS/F435W, ACS/F555W, \\   &  ACS/F658N, WFC3/F689M, ACS/F814W \\
\\
M83  & WFC3/F225W, WFC3/F275W, WFC3/F336W, WFC3/F438W, WFC3/F547M, \\   & WFC3/F555W, WFC3/F657N, WFC3/F689M, WFC3/F814W \\
\\
NGC~628  & WFC3/F275W, WFC3/F336W, ACS/F435W, ACS/F555W, \\   & ACS/F658N, ACS/F814W \\
\\
NGC~4449  & WFC3/F275W, WFC3/F336W, ACS/F435W, ACS/F555W,\\   & ACS/F658N, ACS/F814W \\
\enddata
\end{deluxetable*}

\begin{figure*}[htb!]
    \centering
    \includegraphics[width = 1.0\textwidth]{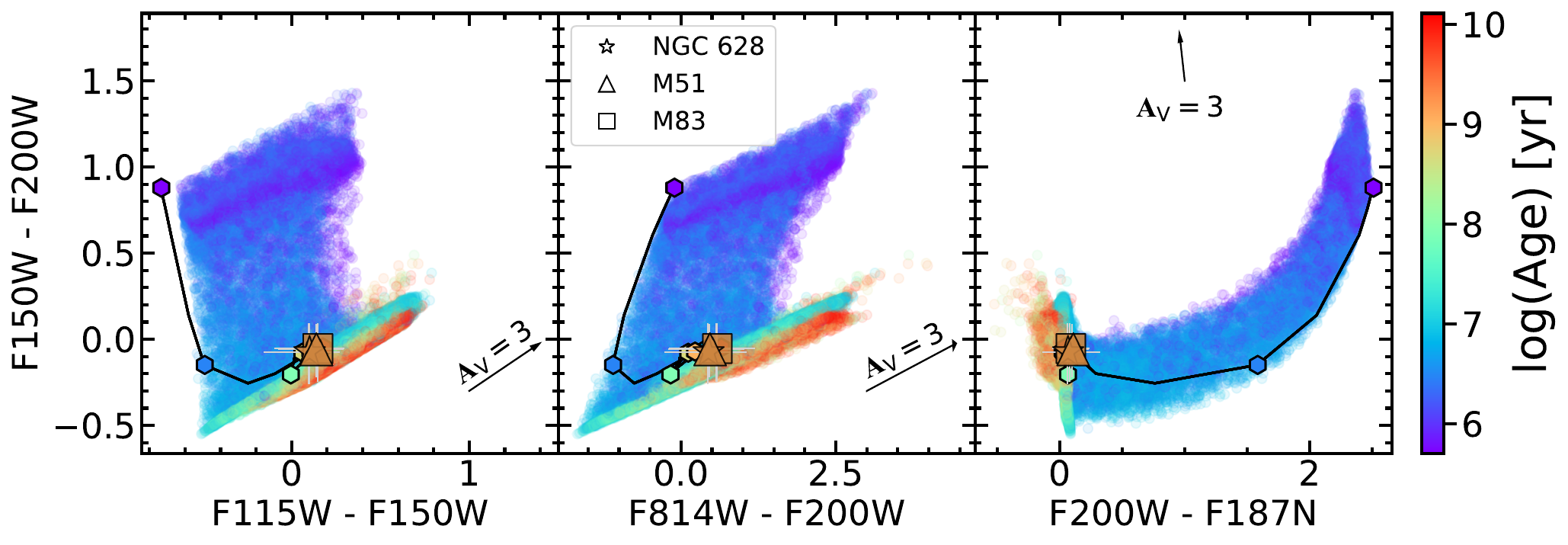}
    \caption{Color-color plots comparing our model library at solar metallicity and observed optically selected star clusters in M51, M83, and NGC 628, for combinations of colors in the NIR. In all the three panels, on the y-axis we plot the F150W - F200W, tracer for stellar ages in the first 10 Myr. Filled circles represent a random subsample (10\%) of the total 10$^6$ simulated clusters, and are color-coded by cluster age. The track of filled hexagons, color-coded by cluster ages and connected by solid black lines, is extracted from the {\tt cigale} SED fitting code considering stellar and nebular emission only with analogous parameters adopted to generate the {\tt slug} libraries. Gold markers represent the median observed colors for the sample of optical star clusters in M51, M83 and NGC 628, where different markers correspond to different galaxies. Error bars show the 16th-84th percentiles of each distribution. The extinction vector is computed from \cite{Fahrion23}.}
    \label{fig:library_solar_OPT}
\end{figure*}

\begin{figure*}[htb!]
    \centering
    \includegraphics[width = 1.0\textwidth]{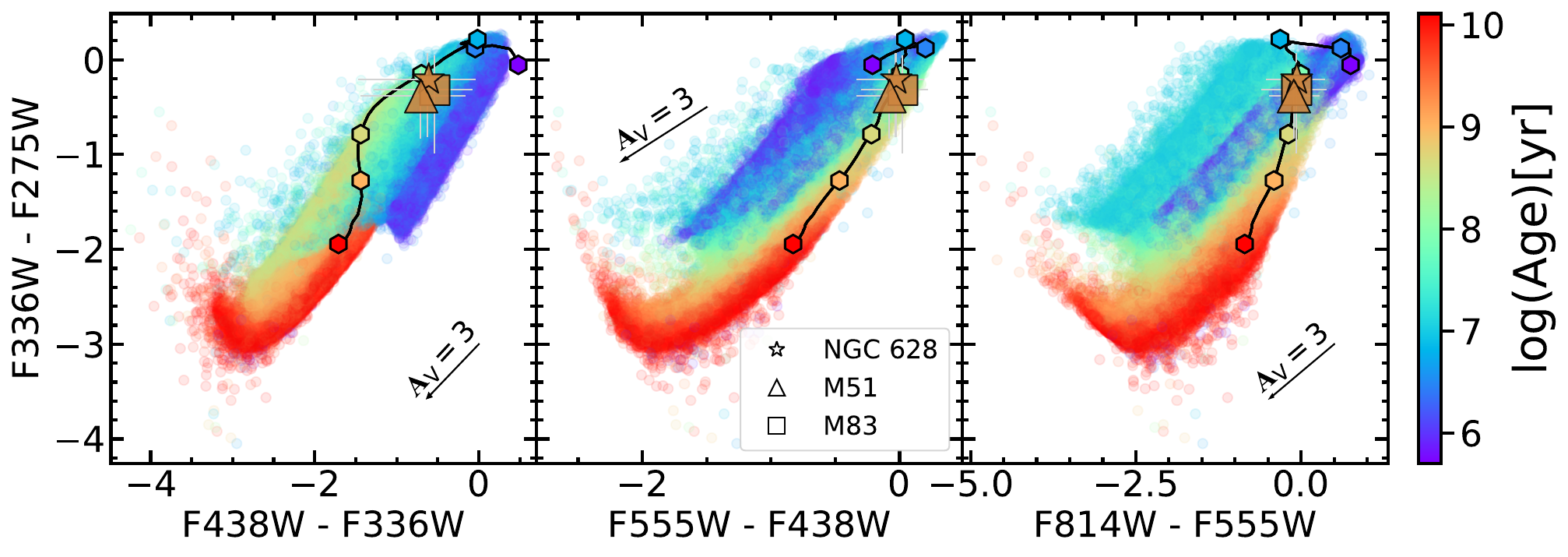}
    \caption{Color-color plots comparing our model library at solar metallicity and observed optically selected star clusters in M51, M83, and NGC 628, for combinations of colors in the UV-optical. In all the three panels, on the y-axis we plot the F336W - F275W. Filled circles represent a random subsample (10\%) of the total 10$^6$ simulated clusters, and are color-coded by cluster age. The track of filled hexagons, color-coded by cluster ages and connected by solid black lines, is extracted from the {\tt cigale} SED fitting code considering stellar and nebular emission only with analogous parameters adopted to generate the {\tt slug} libraries. Gold markers represent the median observed colors for the sample of optical star clusters in M51, M83 and NGC 628, where different markers correspond to different galaxies. Error bars show the 16th-84th percentiles of each distribution. The extinction vector is computed from \cite{Demarchi16}.}
    \label{fig:library_solar_OPT_UVcol}
\end{figure*}

Figures~\ref{fig:library_solar_OPT} and \ref{fig:library_solar_OPT_UVcol} show the corresponding color--color diagrams, where the different markers indicate the median observed colors of the HST-identified YSC populations in the four galaxies.

\section*{C. Comparison with {\tt cigale} for the rest of the galaxies}
\begin{figure*}[htb!]
    \centering
    \includegraphics[width=.32\textwidth]{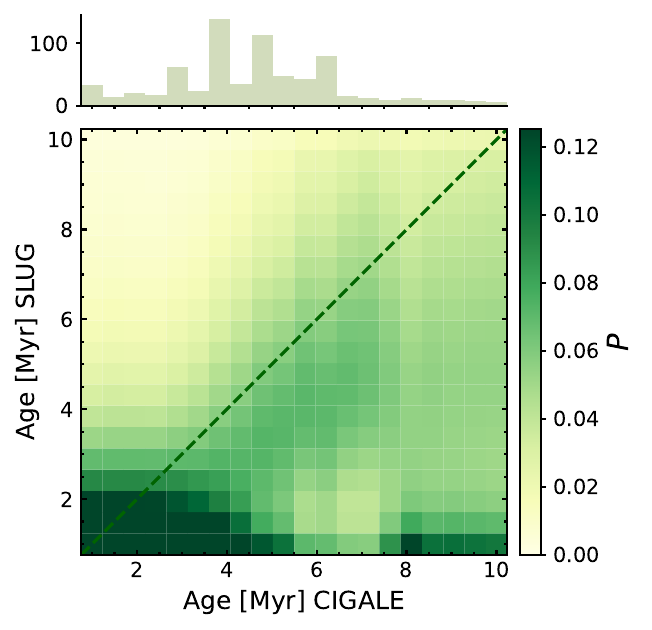}
    \hfill
    \includegraphics[width=.32\textwidth]{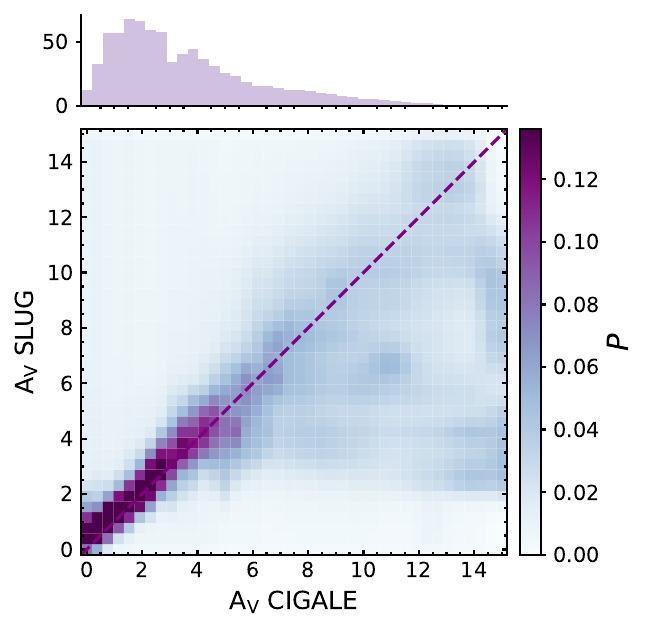}
    \hfill
    \includegraphics[width=.32\textwidth]{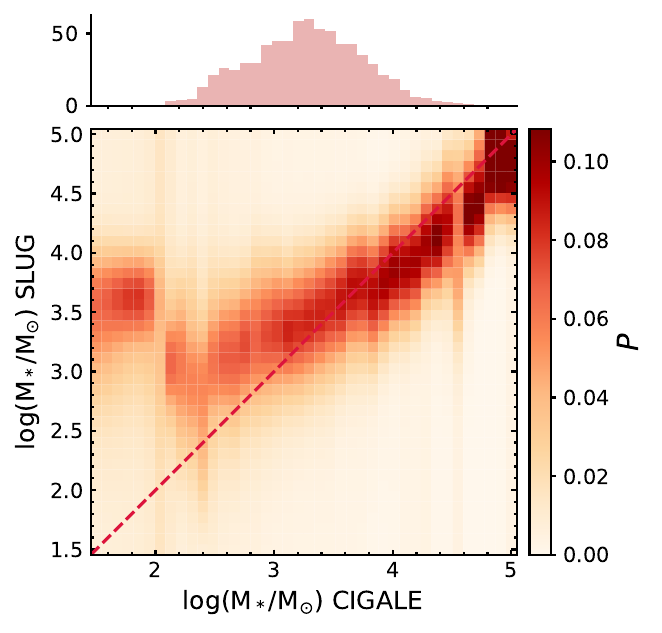}
    \\
    \centering
    \includegraphics[width=.32\textwidth]{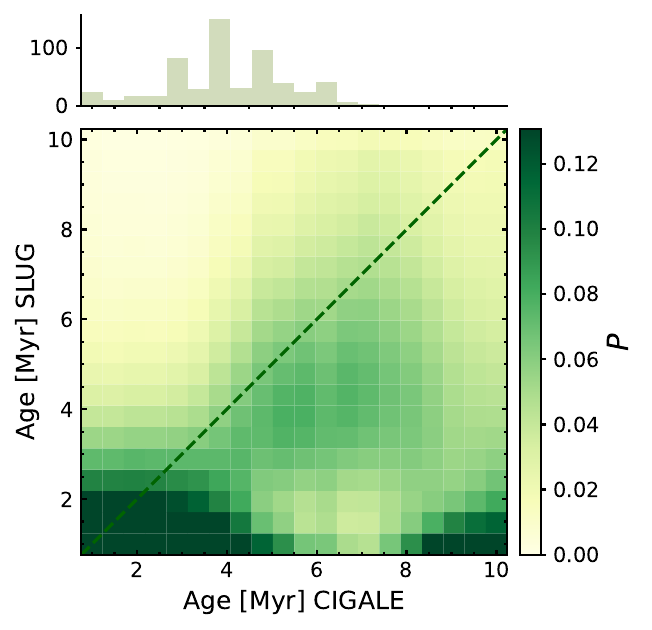}
    \hfill
    \includegraphics[width=.32\textwidth]{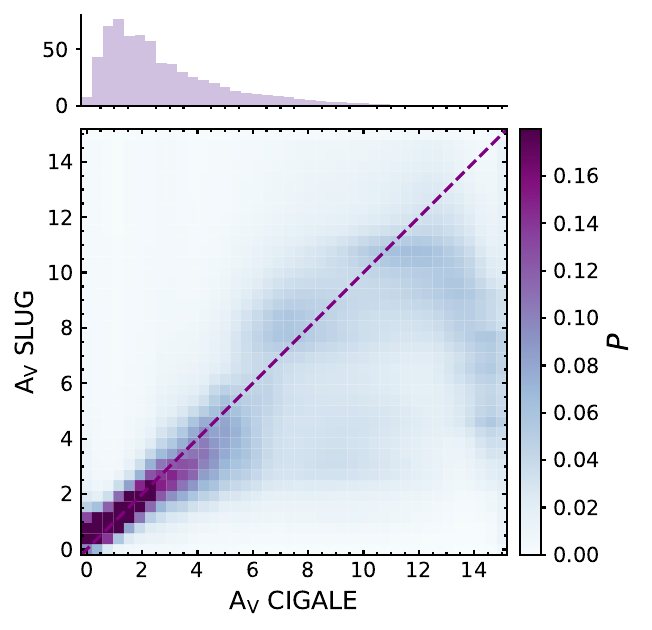}
    \hfill
    \includegraphics[width=.32\textwidth]{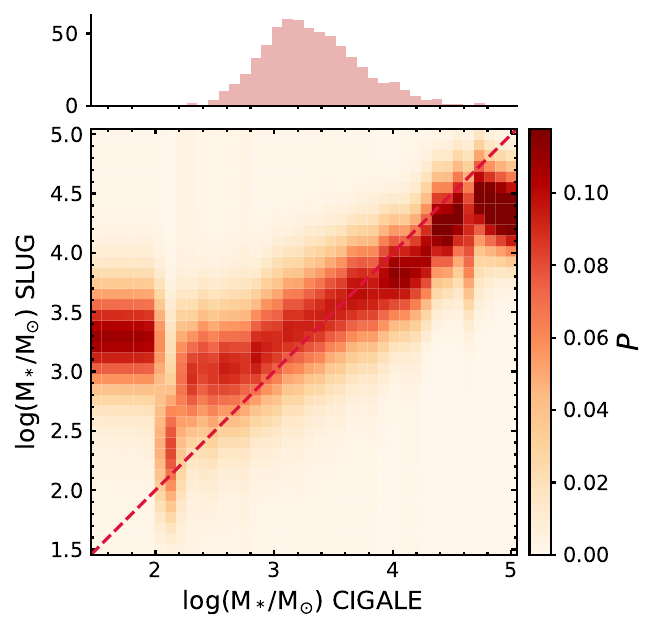}
    \\
    \centering
    \includegraphics[width=.32\textwidth]{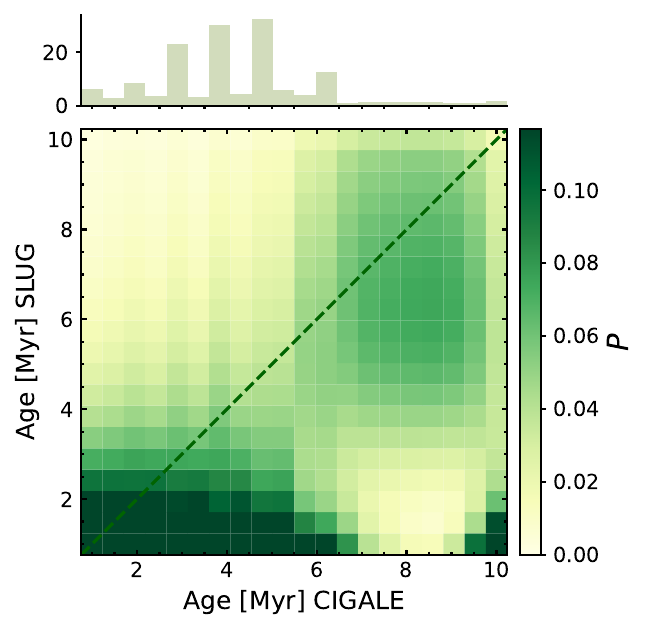}
    \hfill
    \includegraphics[width=.32\textwidth]{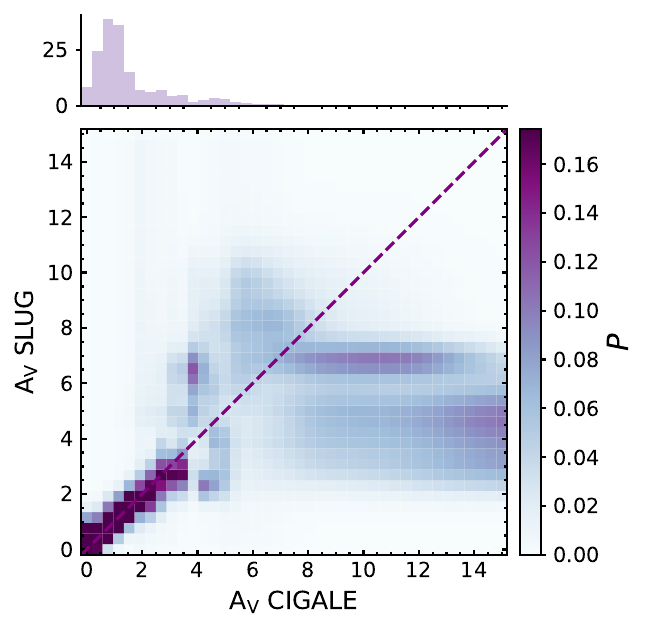}
    \hfill
    \includegraphics[width=.32\textwidth]{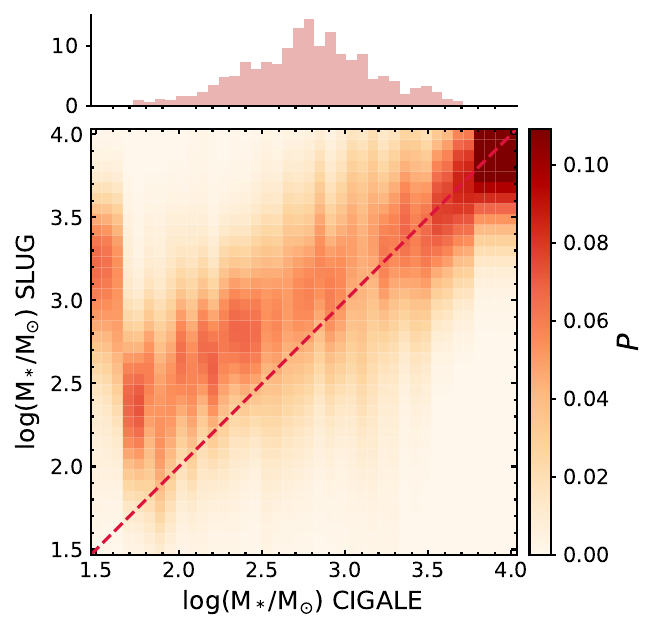}
    \caption{
    Same as the left panels of Fig.~\ref{fig:comp_sampling_likaSLUG}, but for the eYSCI populations of M83 (top row), NGC 628 (middle row), NGC 4449 (bottom row), using the matched grid {\tt cigale4slug}.
}
    \label{fig:galaxies_likaSLUG}
\end{figure*}

\begin{figure*}[htb!]
    \centering
    \includegraphics[width=.32\textwidth]{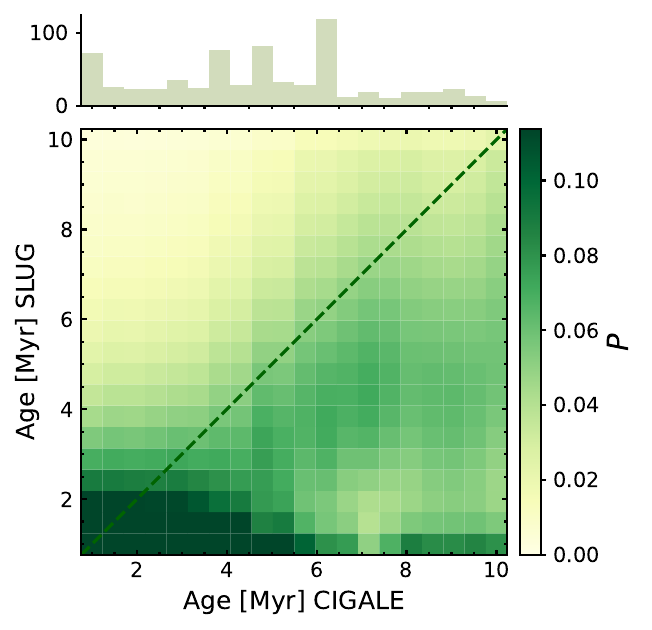}
    \hfill
    \includegraphics[width=.32\textwidth]{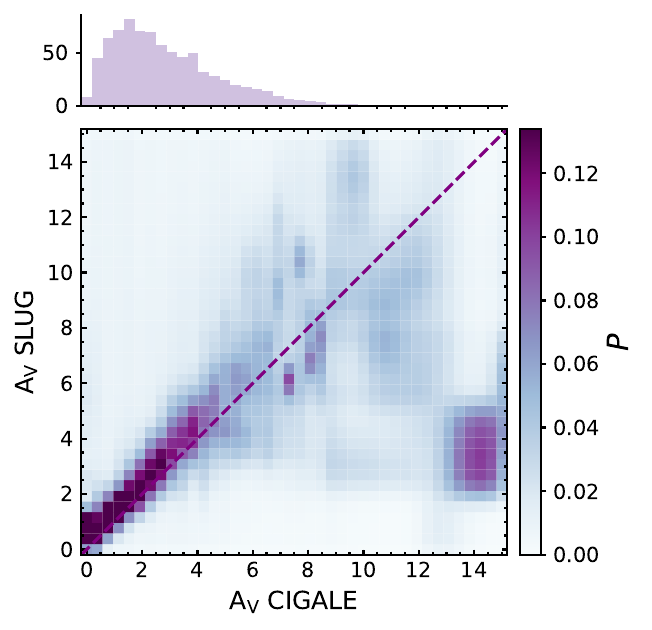}
    \hfill
    \includegraphics[width=.32\textwidth]{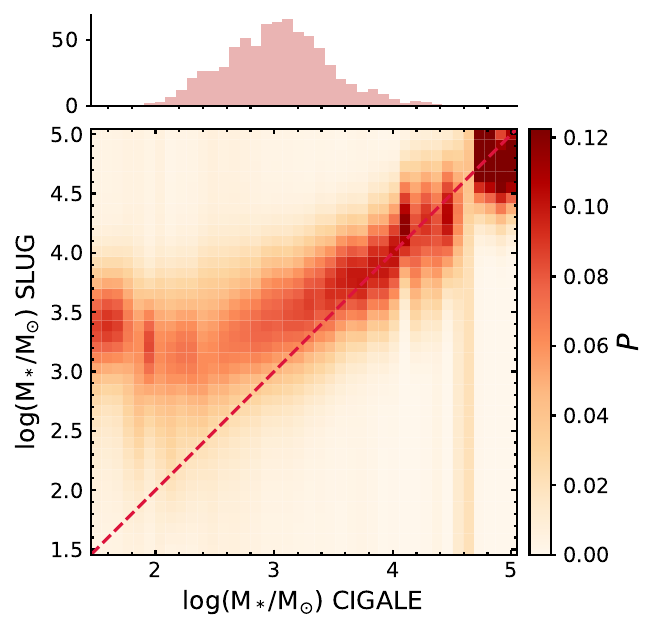}
    \\
    \centering
    \includegraphics[width=.32\textwidth]{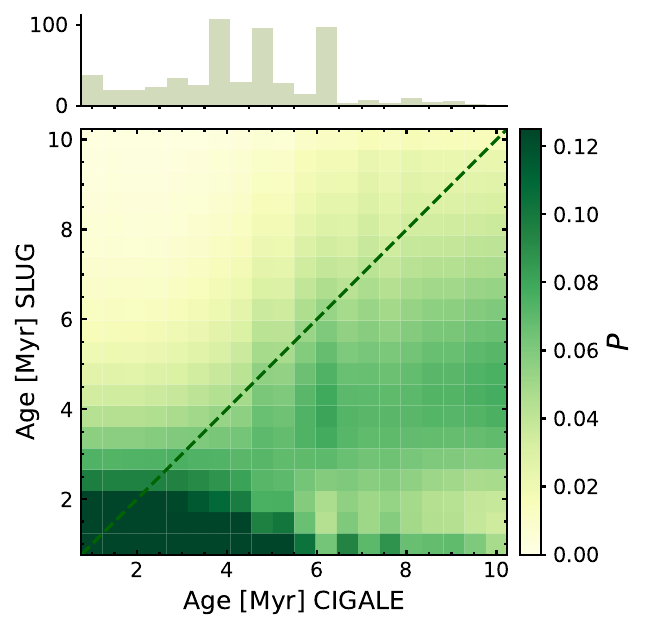}
    \hfill
    \includegraphics[width=.32\textwidth]{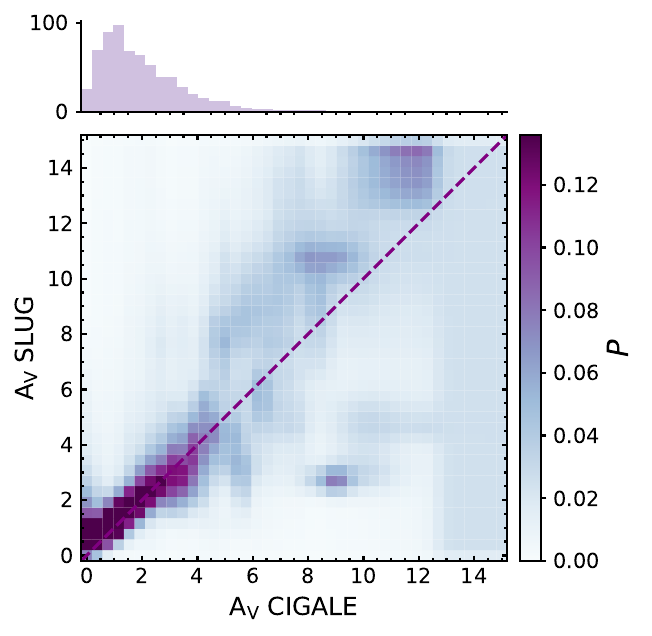}
    \hfill
    \includegraphics[width=.32\textwidth]{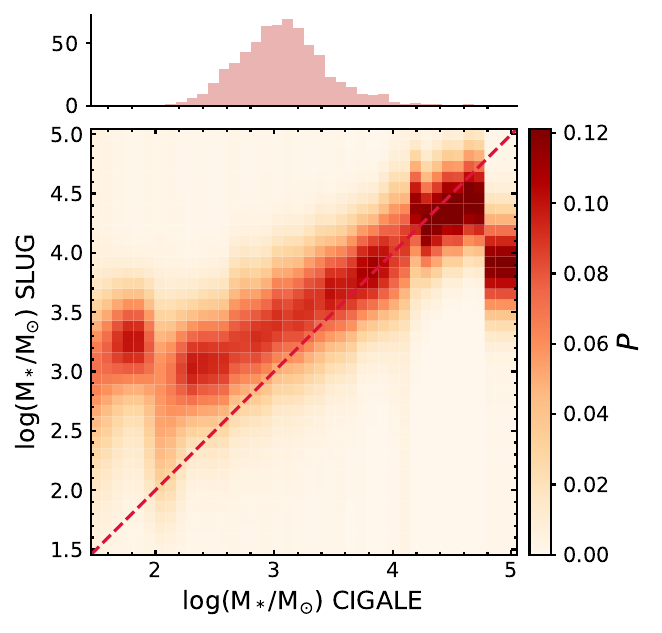}
    \\
    \centering
    \includegraphics[width=.32\textwidth]{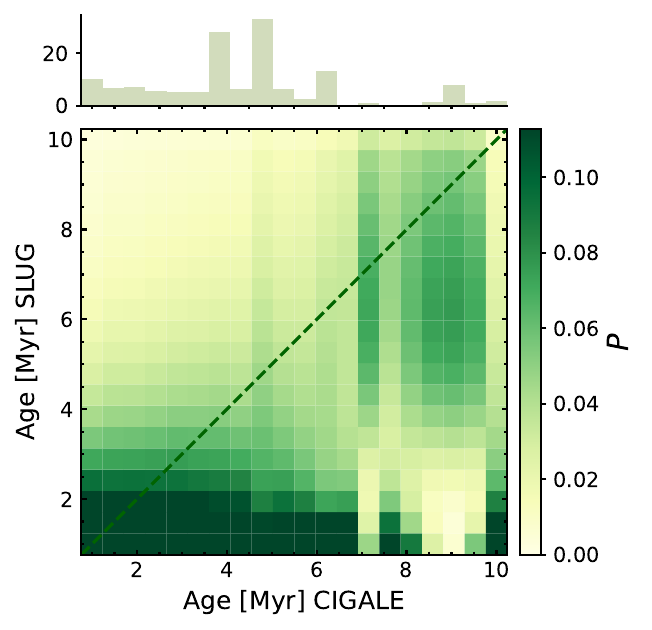}
    \hfill
    \includegraphics[width=.32\textwidth]{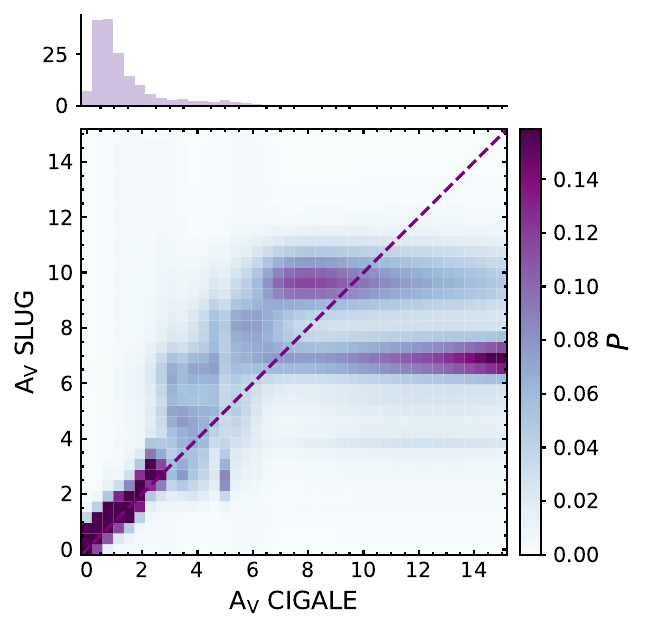}
    \hfill
    \includegraphics[width=.32\textwidth]{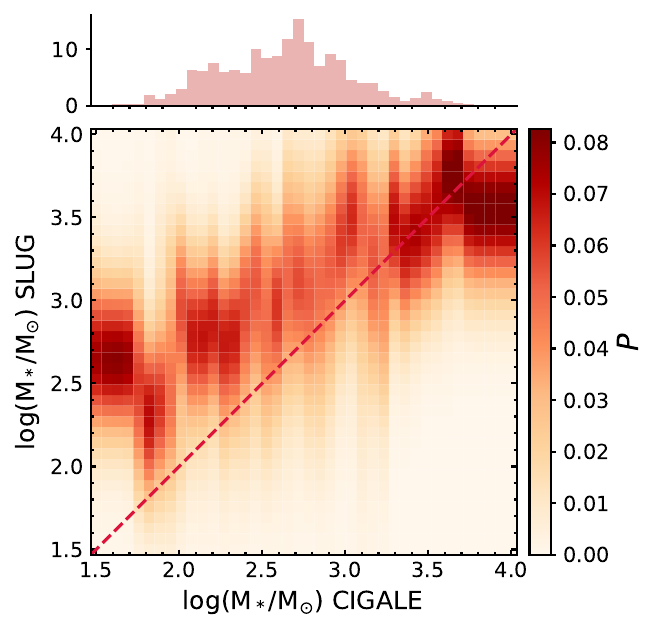}
    
    \caption{
    Same as the right panels of Fig.~\ref{fig:comp_sampling_likaSLUG}, but for the eYSCI populations of M83 (top row), NGC 628 (middle row), NGC 4449 (bottom row), using the {\tt cigale} grid from \cite{Pedrini25}.
}
    \label{fig:galaxies_Pedrini}
\end{figure*}

In this section of the Appendix, we compare the masses, ages, and extinctions inferred by {\tt slug} and {\tt cigale} for the sample of eYSCI in M83, NGC 628, and NGC 4449. The comparison is analogous to the one presented in the main text for M51: Fig.~\ref{fig:galaxies_likaSLUG} shows the results for the matched {\tt cigale4slug} grid (see left panels of Fig.~\ref{fig:comp_sampling_likaSLUG}), and Fig.~\ref{fig:galaxies_Pedrini} those for the grid adopted by \cite{Pedrini25}
(see right panels of Fig.~\ref{fig:comp_sampling_likaSLUG}). The trends are consistent with those found for M51.

\bibliography{Mypapers}{}
\bibliographystyle{aasjournal}

\end{document}